\documentclass[final]{agujournal2025}
\usepackage{amsmath,amssymb,bm,booktabs,multirow,array,makecell,siunitx}
\newcommand{\hitstorm}{\textsf{HITStorm}}
\newcommand{\vmaxx}{$V_{\max}$}
\newcommand{\pminn}{$P_{\min}$}
\newcommand{\rmw}{RMW}
\newcommand{\supptab}[1]{Table~S#1}
\newcommand{\suppfig}[1]{Figure~S#1}
\newcommand{\suppnote}[1]{Text~S#1}

\newsavebox{\HITCaptionBox}
\newlength{\HITGraphicHeight}
\DeclareRobustCommand{\datasetlink}[2]{%
  \leavevmode
  \ifdefined\XeTeXversion
    #2%
  \else
    \pdfstartlink attr {/Border [0 0 0]} user {/Subtype /Link /A << /S /URI /URI (\pdfescapestring{\detokenize{#1}}) >>}#2\pdfendlink
  \fi}
\begin{document}
\makeatletter
\let\@oddhead\@empty
\let\@evenhead\@empty
\makeatother
\title{Forecasting rapid intensity changes and inner-core evolution in tropical cyclones}
\authors{Xinhai Han\affil{1,2}, Zeyi Niu\affil{1}, Wei Huang\affil{1,*}, Sirong Huang\affil{1}, Haofei Sun\affil{1}, Zhaoyang Huo\affil{1}, Jiuke Wang\affil{3}, Guoqi Han\affil{4}, Xiaohui Li\affil{5,2,*} and Jingsong Yang\affil{2,*}}
\affiliation{1}{Shanghai Typhoon Institute, and Key Laboratory of Numerical Modeling for Tropical Cyclone of the China Meteorological Administration, Shanghai 200030, China}
\affiliation{2}{State Key Laboratory of Satellite Ocean Environment Dynamics, Second Institute of Oceanography, Ministry of Natural Resources, Hangzhou 310012, China}
\affiliation{3}{School of Artificial Intelligence, Sun Yat-sen University, Zhuhai 519082, China}
\affiliation{4}{Fisheries and Oceans Canada, Institute of Ocean Sciences, Sidney, V8L 4B2, Canada}
\affiliation{5}{Department of Marine Technology, College of Information Science and Engineering, Ocean University of China, Qingdao 266100, China}
\correspondingauthor{Wei Huang}{huangw@typhoon.org.cn}
\correspondingauthor{Xiaohui Li}{xh\_lee@ouc.edu.cn}
\correspondingauthor{Jingsong Yang}{jsyang@sio.org.cn}
\keypoints{A globally guided model jointly forecasts intensity and multilevel inner-core structure on a 2 km storm-following grid out to 72 hours}{Peak wind and radius of maximum wind errors fall by 15.5 and 20.8 percent relative to Hurricane Analysis and Forecast System forecasts}{Rapid intensification and weakening critical success indices are 2.8 and 1.9 times those of the Global Forecast System over 72 hours}
\maketitle
\setlength{\JustifyingParindent}{\RaggedRightParindent}
\justifying
\begin{abstract}
How well can forecasts capture rapid changes in tropical cyclone intensity and the accompanying evolution of the inner core? HITStorm, a data-driven nested model, advances wind and thermodynamic fields on a 2-km storm-following grid for up to 72 h, using Hurricane Analysis and Forecast System (HAFS) analyses and guidance from a single Global Forecast System (GFS) forecast cycle. Across seven basins, verification against agency records in the International Best Track Archive for Climate Stewardship (IBTrACS) shows that HITStorm reduces mean absolute errors in maximum wind speed and radius of maximum wind by 15.5\% and 20.8\%, respectively, relative to same-initialisation HAFS forecasts over 6--72 h. For 44 tropical cyclone lifecycles, its critical success indices for rapid intensification and rapid weakening are 2.8 and 1.9 times those of GFS, respectively. Against HAFS analyses at the forecast valid times, mean field errors over 6--72 h are lower than those of both forecast systems for all 24 output channels. Independent satellite and airborne radar observations show reductions relative to GFS in radial wind-profile error of 45\% near the surface and 47--50\% at three levels between 850 and 500 hPa. These results show that a globally guided regional forecast can capture rapid intensity changes while resolving how wind speed varies with distance from the eye at multiple levels.
\begin{plainlanguagesummary}
\justifying
A tropical cyclone can strengthen or weaken rapidly. Its strongest winds can also move closer to or farther from the eye, changing which areas experience damaging winds. We developed a model that follows the storm and forecasts its winds and temperature for three days. We tested it in seven ocean basins using records of past storms. It detected rapid strengthening and weakening more successfully than the global weather forecast that guides it. It also predicted peak wind speed and the distance of the strongest winds from the eye more accurately than an operational hurricane forecast started at the same time. Radar measurements from satellites and aircraft provided a separate check. Near the surface and at three heights above it, the model better reproduced how wind speed changed with distance from the eye than the global forecast did. These comparisons show how forecasts can describe both changes in storm strength and the distribution of strong winds around the eye.
\end{plainlanguagesummary}
\end{abstract}

\section{Introduction}
\label{sec:introduction}

Tropical cyclone wind hazards depend on how rapidly a storm changes intensity and how its strongest winds are distributed~\cite{gopalakrishnan2011hwrf,ramstrom2024hafs}. Maximum near-surface wind speed (\vmaxx) and minimum sea-level pressure (\pminn) describe intensity. The eyewall and radius of maximum wind (RMW) locate the strongest winds. The 34, 50 and 64 kt wind radii describe their extent. Rapid intensification (RI), an increase in maximum sustained wind speed of at least \SI{15.4}{\metre\per\second} (30 kt) in 24 h~\cite{kaplan2003ri}, can reorganise the inner core within a day. Rapid weakening (RW) is a decrease of the same magnitude. These changes depend on environmental conditions and inner-core processes and remain difficult to predict~\cite{demaria2021ri}. Joint forecasts of intensity and structure describe both the changing peak winds and their spatial distribution.

Global numerical systems such as the Global Forecast System (GFS) and Integrated Forecasting System (IFS) supply track and environmental guidance. Artificial intelligence models have improved large-scale field and tropical cyclone track forecasts at lower inference costs~\cite{kurth2023fourcastnet,bi2023pangu,lam2023graphcast,moldovan2026aifs}. GenCast extends global forecasting to probabilistic ensembles, and Aurora transfers across weather, ocean-wave and air-quality tasks~\cite{price2025gencast,bodnar2025aurora}. WeatherNext Cyclones jointly predicts cyclone tracks, intensity and wind radii, demonstrating that coarse global inputs contain information sufficient for skilful intensity forecasts~\cite{alet2026wnc}.

Regional models provide spatially detailed storm states. The Hurricane Analysis and Forecast System (HAFS) uses a storm-following nest, with kilometre-scale spacing supporting the representation of eyewall convection and local wind extremes~\cite{gopalakrishnan2011hwrf,ramstrom2024hafs}. Models conditioned on global guidance combine regional prediction with the evolving environment. HITS uses AIFS guidance to improve cyclone intensity, precipitation and mesoscale structure~\cite{niu2026hits}. CorrDiff demonstrates multivariate downscaling to \SI{2}{\kilo\metre}~\cite{mardani2025corrdiff}, while StormCast and HRRRCast develop autoregressive regional forecasts conditioned on large-scale fields~\cite{pathak2026stormcast,abdi2026hrrrcast}. Global forecasts also supply initial and boundary conditions for hybrid numerical cyclone prediction~\cite{xu2025aiwrf} and environmental inputs for forecasting intensity sequences and RI/RW~\cite{qu2026tifnet}.

Spatially resolved inner-core forecasts connect intensity changes to the evolution of the eyewall, radial wind gradients and multilevel circulation. Similar peak winds or central pressures can accompany different wind radii, azimuthal asymmetries and vertical structures. Synthetic aperture radar (SAR) and other satellite wind data~\cite{han2023sar,han2024fy,han2025fy}, sparse dropsonde observations and global analyses have supported surface and multilevel inner-core reconstruction at observation times~\cite{han2025dropsonde,han2026diffusion,han2026qifeng,hanjames}. Forecasting their subsequent evolution requires advancing the regional state while incorporating changes in the surrounding atmosphere. A storm-centred model can combine a detailed local representation with a broader view of the synoptic environment throughout this forecast.

Here we introduce \hitstorm{}, a data-driven nested framework for joint multiday forecasts of tropical cyclone intensity changes and multilevel inner-core structure worldwide at \SI{2}{\kilo\metre} resolution. Local and synoptic-scale GFS forecast guidance drives the evolution of wind and thermodynamic fields on a storm-following regional grid, using only near-real-time operational inputs available at initialisation. Across seven basins, HITStorm outperforms same-initialisation forecasts from HAFS, a leading high-resolution operational tropical cyclone model, in maximum-wind, RMW and RI prediction over the first 48 h. It also provides more accurate registered-field forecasts across all 24 channels on average over the full forecast range. We evaluate intensity and rapid intensity changes against IBTrACS~\cite{knapp2010ibtracs}, multivariable fields against HAFS analyses, and inner-core wind structure against independent SAR and airborne tail Doppler radar (TDR) observations. Guidance and training-horizon ablations assess the contributions of synoptic-scale environmental information and multistep training. These experiments test whether a globally guided regional model can jointly predict rapid intensity changes and the accompanying reorganisation of multilevel inner-core wind and thermodynamic structure. Forecasting both storm intensity and the location and extent of strong winds can support spatially detailed wind-hazard assessment and disaster risk reduction.

\newcommand{\forecastCurveKey}{Curves and markers for each method are identified in the legend. }
\newcommand{\windMapKey}{Shading shows 10 m wind speed with a common linear colour scale across methods and times within each case. Black arrows of equal length indicate wind direction. }
\newcommand{\forecastHorizonKey}{Pale beige shading marks forecast lead times beyond the 48 h training horizon. }
\newcommand{\eventWindowKey}{Pale grey-blue shading marks the 24 h event window, and a grey vertical dashed line marks its endpoint. }
\newcommand{\observationMarkerKey}{Open symbols show individual-storm means, and filled symbols show means over all pairs. Open symbols are offset horizontally to avoid overlap. }

\section{Data and Methods}
\label{sec:data_methods}

\subsection{Problem formulation and data flow}
\label{sec:problem_definition}

\begin{figure*}[!t]
\centering
\sbox{\HITCaptionBox}{\begin{minipage}{\linewidth}
\caption{Global tropical cyclone inner-core forecasting with \hitstorm{}. Two HAFS analyses initialise the regional state. At each 6-h step, the model combines the two most recent states with local and native-grid synoptic-scale GFS fields from one forecast cycle. Each prediction replaces the older state and feeds the next step, extending forecasts to 72 h. Dashed arrows denote omitted steps. Thumbnails show 10-m wind speed and 850-hPa temperature and specific humidity. Local maps display a 400-km square within the full 768-km square model domain. Wind speed uses a shared square-root colour scale ($\gamma=0.5$) from 0 to 63 m s$^{-1}$, with higher values shown in the uppermost colour.}
\label{fig:dataflow}
\end{minipage}}
\setlength{\HITGraphicHeight}{\dimexpr\textheight-\ht\HITCaptionBox-\dp\HITCaptionBox-2\baselineskip\relax}
\includegraphics[width=\linewidth,height=\HITGraphicHeight,keepaspectratio]{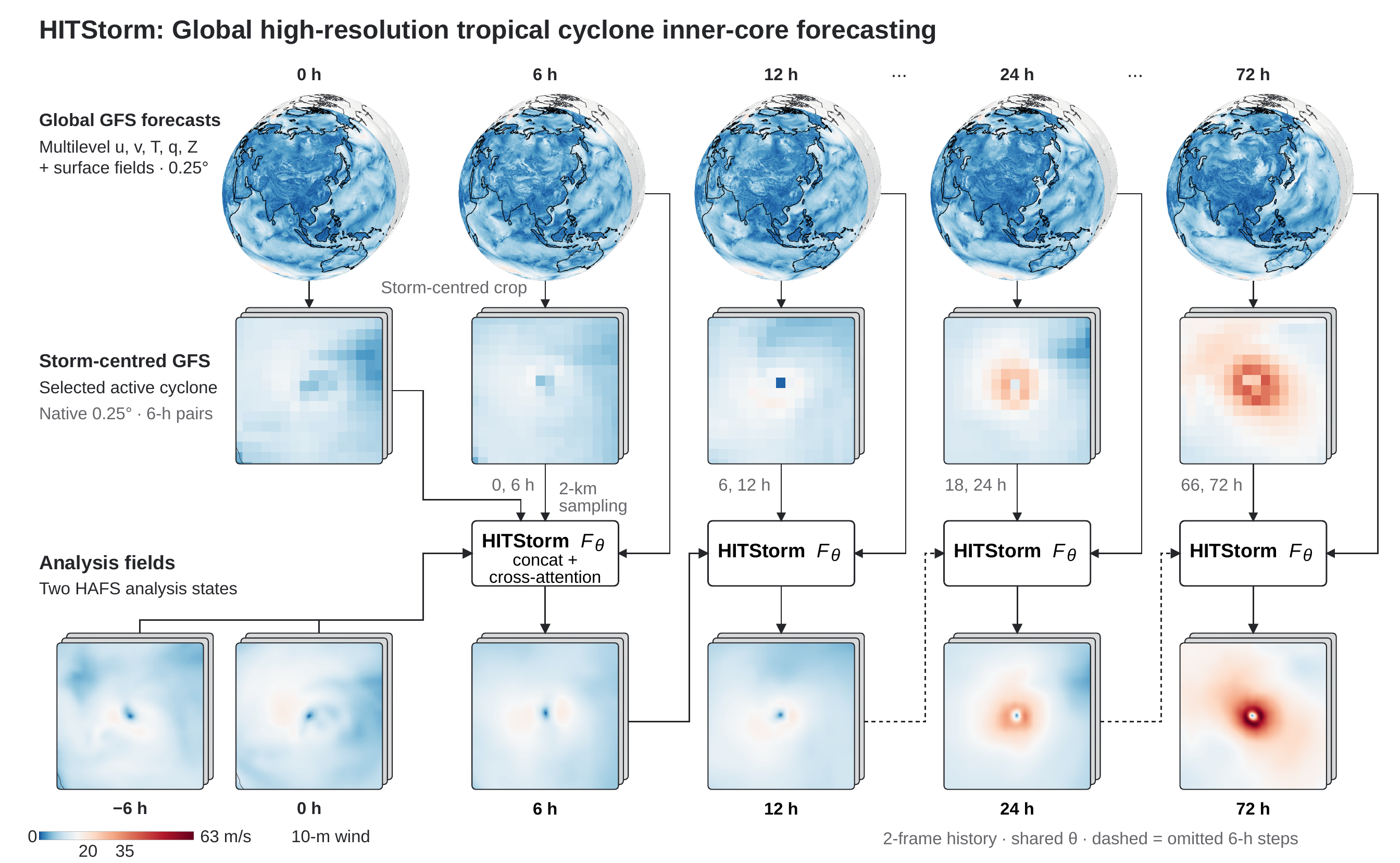}
\par\usebox{\HITCaptionBox}
\end{figure*}

\hitstorm{} predicts the evolution of a moving regional domain conditioned on global forecasts. Figure~\ref{fig:dataflow} illustrates its inputs at two scales and autoregressive update sequence. Forecast inference uses only near-real-time operational inputs available at initialisation. The data-driven one-way nesting conditions each regional prediction on a prescribed GFS forecast cycle through local-grid inputs and synoptic-scale cross-attention. For a forecast initialised at $t_0$, the inputs comprise two storm-centred states from HAFS analysis fields at $t_0-6$~h and $t_0$, together with global guidance at subsequent valid times from a single GFS forecast initialisation. The model advances in 6-h steps:
\begin{equation}
  \label{eq:hitstorm_forecast}
  \widehat{\bm X}_{t+6}
  = F_{\theta}\!\left(
      \widetilde{\bm X}_{t-6:t},
      \bm G^{\mathrm{local}}_{t:t+6},
      \bm G^{\mathrm{native}}_{t:t+6},
      \bm S_{t+6},\tau
    \right),
\end{equation}
where $\theta$ denotes the model parameters shared across forecast steps, $\bm X$ is the \SI{2}{\kilo\metre} storm state, $\bm G^{\mathrm{local}}$ and $\bm G^{\mathrm{native}}$ are the local and native-resolution GFS representations, $\bm S_{t+6}$ comprises static fields on the target-time regional grid, and $\tau$ is a continuous forecast lead-time encoding. The autoregressive state $\widetilde{\bm X}$ uses HAFS analysis fields at $t_0-6$~h and $t_0$, followed by model predictions $\widehat{\bm X}$ at subsequent times. Each prediction is fed back, and the two most recent states are used for the next step. The output is positioned at the GFS-diagnosed storm centre at the corresponding lead time. The conditioned guidance therefore supplies the track, while the model predicts intensity and storm-relative structure.

The storm state is defined on a $384\times384$ azimuthal equidistant projection grid with \SI{2}{\kilo\metre} spacing, covering approximately \SI{768}{\kilo\metre}$\times$\SI{768}{\kilo\metre}. Its 24 channels comprise $u,v,T,q,Z$ at 200, 500, 700 and \SI{850}{\hecto\pascal}, together with mean sea-level pressure, 10-m $u/v$ wind and 2-m temperature. The GFS inputs contain the same near-surface variables and $u,v,T,q,Z$ at 925, 850, 700, 500, 300 and \SI{200}{\hecto\pascal}, giving 34 dynamic channels. The six static channels are the sine and cosine of latitude and longitude, normalised terrain elevation, and a land mask. All forecast variables are standardised channel by channel using training-set statistics.

The test sample spans the North Atlantic, Central North Pacific, Eastern North Pacific, Western North Pacific, North Indian, South Indian and South Pacific basins. The data span June 2023 to August 2026 and are partitioned by complete tropical cyclone lifecycle, with all forecast initialisations from a given cyclone assigned to the same subset. Candidate cyclones from the 2024 season are stratified by basin and divided approximately equally between training and testing. Ten additional cyclones from August 2026, whose lifecycles do not overlap the training or development sets, are included in the test set. The training set contains 259 cyclones and 3,319 initialisations. The development set comprises 16 cyclones selected using stratified selection and 374 initialisations, approximately 10\% of the combined training and development initialisations, and is used for model selection. The test set contains 60 cyclones and 771 initialisations, including Lola, which occurred in October 2023 and belongs to the 2024 cyclone season. By basin at initialisation, the North Atlantic, Central North Pacific, Eastern North Pacific, Western North Pacific, North Indian, South Indian and South Pacific contain 118, 44, 145, 305, 17, 96 and 46 initialisations, respectively. The North Indian basin includes the Arabian Sea and Bay of Bengal. Evaluation of operational intensity forecasts and RI/RW requires HAFS initial analysis fields at the forecast initialisation time and 6~h earlier, a complete 0--72~h GFS forecast from the same initialisation, and IBTrACS reference values. These requirements yield 513 initialisations from 49 independent lifecycles. Of these, 44 lifecycles provide 5121 forecast samples common to all four products, and 49 lifecycles provide 3694 valid 24-h windows for \hitstorm--GFS--IBTrACS comparisons. Evaluation of two-dimensional structure requires high-resolution HAFS analysis reference fields at every forecast lead time and therefore uses a stricter subset of 132 initialisations, 26 lifecycles and 1584 initialisation--lead-time pairs. The three-forecast field comparison retains 1383 pairs meeting the shared registration requirements described below. Evaluation spans 0--72~h throughout this study. Statistics and figures distinguish the 6--48~h range covered during training from the 54--72~h autoregressive forecast lead times beyond the training horizon. HAFS analysis fields provide training supervision and the reference for two-dimensional structure. Independent structural verification uses SAR and TDR reference observations.

\subsection{Storm-centre registration and global guidance}
\label{sec:registration_guide}
HAFS uses online vortex tracking to move its high-resolution nested domain with the storm~\cite{ramstrom2024hafs}. We organise the regional forecasts in storm-centred coordinates and diagnose the centre independently in HAFS and GFS fields using a 10-m cyclonic tangential circulation operator. The search is seeded from an existing anchor. Within a \SI{225}{\kilo\metre} search radius, it evaluates azimuthally averaged cyclonic circulation over radii of 15--\SI{165}{\kilo\metre}, followed by subgrid refinement at \SI{2}{\kilo\metre} increments. Weak systems may lack a uniquely defined centre, so disagreement between centre-detection operators and the search-boundary status are retained for quality control.

Training targets are constructed by relocating the vortex anomalies in HAFS fields to the GFS centres at the corresponding valid times, combining them with the environmental fields at the target locations and sampling onto the regional grid. During inference, at each autoregressive step, both branches read the same pair of native \ang{0.25} GFS fields at $t$ and $t+6$~h from a single forecast initialisation and construct complementary representations. The local branch uses differentiable bilinear sampling to generate a storm-relative \SI{2}{\kilo\metre} view, explicitly retaining the fractional offset of the storm centre from the nearest native grid point. The information resolution of this local view is set by the native GFS field. The synoptic-scale branch directly encodes the same pair of $256\times256$ native fields at their original resolution. Each field spans approximately \ang{64} in both latitude and longitude, with its physical extent varying with latitude. Coordinate-aware cross-attention uses grid spacing and storm-centre registration offsets to fuse the encoded features from the two branches.

Training uses GFS analysis fields at successive valid times as guidance. Testing uses GFS forecast fields from a single initialisation as guidance. At each test forecast step, the local and synoptic-scale branches read the fields valid at $t$ and $t+6$~h from that same GFS forecast cycle, up to 72~h. Both data sources share the same variables and grid definitions. Each test forecast starts from the HAFS analysis fields at $t_0-6$~h and $t_0$. All storm fields after $t_0$ are predicted by \hitstorm{} itself and fed back as inputs for subsequent steps. Each new forecast field replaces the older of the two storm-state inputs, so the initial fields are progressively replaced by the model's own outputs. HAFS fields provide training targets and verification references. Best-track records provide intensity verification.

\subsection{Model architecture and direct state prediction}
\label{sec:model_architecture}
The model uses a convolutional U-shaped encoder--decoder with Transformer fusion at the bottleneck and a separate synoptic-scale encoder, with approximately 64 million parameters. The local encoder takes the channel-wise concatenation of the two most recent storm states, two local GFS fields and static fields, while a separate encoder processes the corresponding pair of native-grid GFS fields (Fig.~\ref{fig:dataflow}). At the bottleneck, coordinate-aware cross-attention uses local features as queries and synoptic-scale features as keys and values, followed by window self-attention using the shifted-window mechanism of Swin Transformer~\cite{liu2021swin}. Skip connections carry local encoder features to the decoder following the multiscale design of U-Net~\cite{ronneberger2015unet}. Continuous Fourier lead-time encoding modulates the residual convolutional blocks in the encoders and decoder through feature scaling and shifting.

The decoder directly predicts the standardised 24-channel state at the next time step, maintaining a consistent physical representation for the training target, forecast product and autoregressive feedback. The output layer is initialised with a small variance.

\subsection{Multistep autoregressive training}
\label{sec:training}

Training begins with single-step teacher forcing, followed by closed-loop autoregressive curriculum stages spanning 12, 24 and 48~h. The longest stage unrolls eight 6-h steps, with backpropagation truncated to two steps. The single-step stage uses the AdamW optimiser~\cite{loshchilov2019adamw} with an initial learning rate of $2\times10^{-4}$, 500 warm-up steps and cosine annealing. The autoregressive stages use a learning rate of $5\times10^{-5}$. Training uses bfloat16 precision, float32 loss accumulation and gradient-norm clipping at 1.0 on five A100 graphics processing units. Per-device batch sizes are 5, 3, 1 and 1 across the four stages, with three-step gradient accumulation in the 24- and 48-h stages.

The single-step teacher-forcing loss is $\mathcal L_{\mathrm{state}}+0.05\,\mathcal L_{\mathrm{spectral}}$. During the 12-, 24- and 48-h closed-loop autoregressive stages, the total loss is
\begin{equation}
  \mathcal L =
  \mathcal L_{\mathrm{state}}
  +0.05\,\mathcal L_{\mathrm{spectral}}
  +0.02\,\mathcal L_{V_{\max}} .
\end{equation}
Here, $\mathcal L_{\mathrm{state}}$ is the state mean-squared error with channel weights proportional to the inverse variance of the standardised training-set tendencies and rescaled to have a mean of 1. The spectral term constrains amplitude and coherence over wavelengths of 8--\SI{256}{\kilo\metre} for mean sea-level pressure, 10-m $u/v$ wind, $Z_{500}$ and $Z_{850}$. The term $\mathcal L_{V_{\max}}$ is a normalised mean-squared error in the hard maximum wind speed over the full model grid, computed at each forecast step as the batch mean of $[(\widehat V_{\max}-V_{\max})/\SI{20}{\metre\per\second}]^2$.

Model parameters are selected using $\mathcal L_{\mathrm{state}}+0.05\,\mathcal L_{\mathrm{spectral}}$ over complete autoregressive forecasts on the development set. The $V_{\max}$ term in the training objective is excluded from model selection. Errors in \vmaxx, \pminn, \rmw{} and radial profiles are recorded as supplementary diagnostics. Extending the required continuous data sequence from 48 to 72~h reduces eligible training initialisations from 1381 to 886 (35.8\%) and development initialisations from 191 to 119 (37.7\%), also reducing coverage of storms and lifecycle stages. The main model therefore uses the more broadly sampled 48-h closed-loop training set and the parameters with the best development-set performance in that stage. During inference, continuous lead-time encoding and GFS guidance at both scales from a single initialisation support autoregressive forecasts to 72~h. The 6--48~h lead times lie within the training horizon, whereas 54--72~h evaluates continued autoregressive prediction beyond that horizon. Each reported configuration uses fixed model parameters for all test forecasts.

The guidance ablation retains local GFS inputs and the network backbone under the same 48-h training horizon, removing synoptic-scale meteorological information by masking the encoded features of that branch before cross-attention. The configuration and results of the additional environmental conditioning experiment are provided in \supptab{5}, \supptab{6}, \suppnote{4} and \suppnote{5}.

\subsection{Statistical Analyses}
\label{sec:evaluation}
\label{sec:evidence_chains}
Forecast intensity, storm size and rapid intensity changes are evaluated against the USA agency fields in IBTrACS. Structural verification uses valid-time HAFS analysis fields and independent SAR and airborne Doppler radar observations~\cite{fischer2022tcradar}. TDR profiles use the height-dependent storm centres supplied with the observations~\cite{fischer2024tilt}. All forecast methods are compared on common initialisation--lead-time samples. A missing method or reference removes that sample from every method. RMW is diagnosed with 2-km annuli for HITStorm, 25-km annuli on the native GFS grid, and the operational tracker for HAFS forecasts. This comparison measures the skill of the native products against the agency reference. The registered field comparison separately diagnoses RMW from the two-dimensional wind fields.

Warm-core contrast follows the temperature-anomaly interpretation of warm-core structure~\cite{stern2012warmcore} and is defined as the largest core-to-environment temperature difference among 200, 500, 700 and 850 hPa, using area means within 50 km and in the 200--300 km annulus. Core humidity is mean 700-hPa relative humidity within 100 km, motivated by observed inner-core dry-air effects~\cite{alvey2022dorian}. Relative humidity is computed from temperature, specific humidity and pressure using Bolton's liquid-water saturation-vapour-pressure expression~\cite{bolton1980}. Core circulation is mean 850-hPa relative vorticity within 100 km, derived from boundary circulation as a diagnostic of inner-core vorticity structure~\cite{rogers2013innercore}. Wind symmetry is the fraction of 850-hPa horizontal wind energy in the axisymmetric radial and tangential components within 100 km~\cite{miyamoto2013transition,wang2014megi}.

RI and RW are 24-h changes in maximum wind speed of at least $+30$ kt and at most $-30$ kt, respectively, evaluated in sliding windows at 6-h intervals. Each method supplies its own window-start and window-end intensities. The HITStorm 0--24-h window starts from the initial HAFS analysis. We report the critical success index, probability of detection and false alarm ratio, together with continuous intensity and structure errors. Paired error differences use 95\% bootstrap intervals clustered by storm lifecycle. SAR processing and sample selection are described in \suppnote{8}. Observation matching, spatial diagnostics, metric definitions and statistical procedures are given in \suppnote{10}.

\section{Results}
\label{sec:results}

Across seven basins, HITStorm outperforms GFS and same-initialisation HAFS forecasts in maximum-wind and RMW prediction over 6--72 h (Table~\ref{tab:forecast_skill}). Its continuous state forecasts also improve RI/RW skill over GFS and reduce registered field errors across all 24 channels relative to HAFS forecasts.

\begin{table*}[!htbp]
  \centering
  \caption{\textbf{Operational forecast errors against IBTrACS reference values.} Mean absolute errors use common samples from 44 storm lifecycles. The 6--48 h and 6--72 h ranges contain 3602 and 5121 \vmaxx/\pminn{} values, and 3598 and 5110 RMW values, respectively. HAFS forecasts share the HITStorm initialisation time. The last two columns show paired absolute-error differences (HITStorm minus GFS or HAFS), with 95\% bootstrap intervals clustered by storm lifecycle. Negative values favour HITStorm.}
  \label{tab:forecast_skill}
  \small
  \setlength{\tabcolsep}{3pt}
  \renewcommand{\arraystretch}{1.2}
  \begin{tabular*}{\linewidth}{@{\extracolsep{\fill}}lrrrrr@{}}
    \toprule
    Metric & \hitstorm & \makecell{Native\\GFS} & \makecell{HAFS\\forecast} & \makecell{\hitstorm$-$GFS\\95\% interval} & \makecell{\hitstorm$-$HAFS\\95\% interval} \\
    \midrule
    \multicolumn{6}{l}{\textit{Full forecast range: 6--72 h}} \\
    \vmaxx{} (\si{\metre\per\second}) & 5.437 & 6.841 & 6.435 & \makecell[r]{-1.404\\{}[-2.533, -0.351]} & \makecell[r]{-0.998\\{}[-1.704, -0.223]} \\
    \pminn{} (\si{\hecto\pascal}) & 8.054 & 8.505 & 8.318 & \makecell[r]{-0.451\\{}[-1.820, +0.706]} & \makecell[r]{-0.264\\{}[-1.046, +0.571]} \\
    \rmw{} (\si{\kilo\metre}) & 34.749 & 42.567 & 43.902 & \makecell[r]{-7.818\\{}[-10.260, -4.851]} & \makecell[r]{-9.154\\{}[-14.670, -4.499]} \\
    \addlinespace
    \multicolumn{6}{l}{\textit{Within the training horizon: 6--48 h}} \\
    \vmaxx{} (\si{\metre\per\second}) & 5.283 & 6.753 & 6.056 & \makecell[r]{-1.470\\{}[-2.614, -0.388]} & \makecell[r]{-0.772\\{}[-1.421, -0.082]} \\
    \pminn{} (\si{\hecto\pascal}) & 7.522 & 8.045 & 7.595 & \makecell[r]{-0.523\\{}[-2.008, +0.656]} & \makecell[r]{-0.073\\{}[-0.900, +0.823]} \\
    \rmw{} (\si{\kilo\metre}) & 32.213 & 40.205 & 42.192 & \makecell[r]{-7.992\\{}[-10.549, -5.132]} & \makecell[r]{-9.979\\{}[-15.881, -5.058]} \\
    \bottomrule
  \end{tabular*}
\par\smallskip
\begin{minipage}{\linewidth}
\footnotesize\raggedright RMW is diagnosed from native 2 km HITStorm fields, native \ang{0.25} GFS fields and the HAFS operational tracker.
\end{minipage}
\end{table*}

\subsection{Inner-core evolution during rapid intensification and rapid weakening}
\label{sec:results_cases}

\begin{figure}[!htbp]
\centering
\sbox{\HITCaptionBox}{\begin{minipage}{\linewidth}
\caption{Kirk rapid intensification, initialised at 18:00 UTC on 2 October 2024. (a) Forecast and HAFS analysis 10-m winds on a 768-km square about the GFS centre. Crosses mark the centre, equal-length arrows show direction, and colours show wind speed. (b--d) Maximum wind, minimum pressure and RMW, with IBTrACS references and HAFS tracker forecasts. (e) Radial-profile RMSE against HAFS analysis. (f--i) Warm-core contrast, 700-hPa relative humidity, 850-hPa relative vorticity and axisymmetric wind-energy fraction. Blue-grey shading marks the 0--24 h event window and beige shading marks leads beyond 48 h.}
\label{fig:ri_case}
\end{minipage}}
\setlength{\HITGraphicHeight}{\dimexpr\textheight-\ht\HITCaptionBox-\dp\HITCaptionBox-2\baselineskip\relax}
\includegraphics[width=0.98\linewidth,height=\HITGraphicHeight,keepaspectratio]{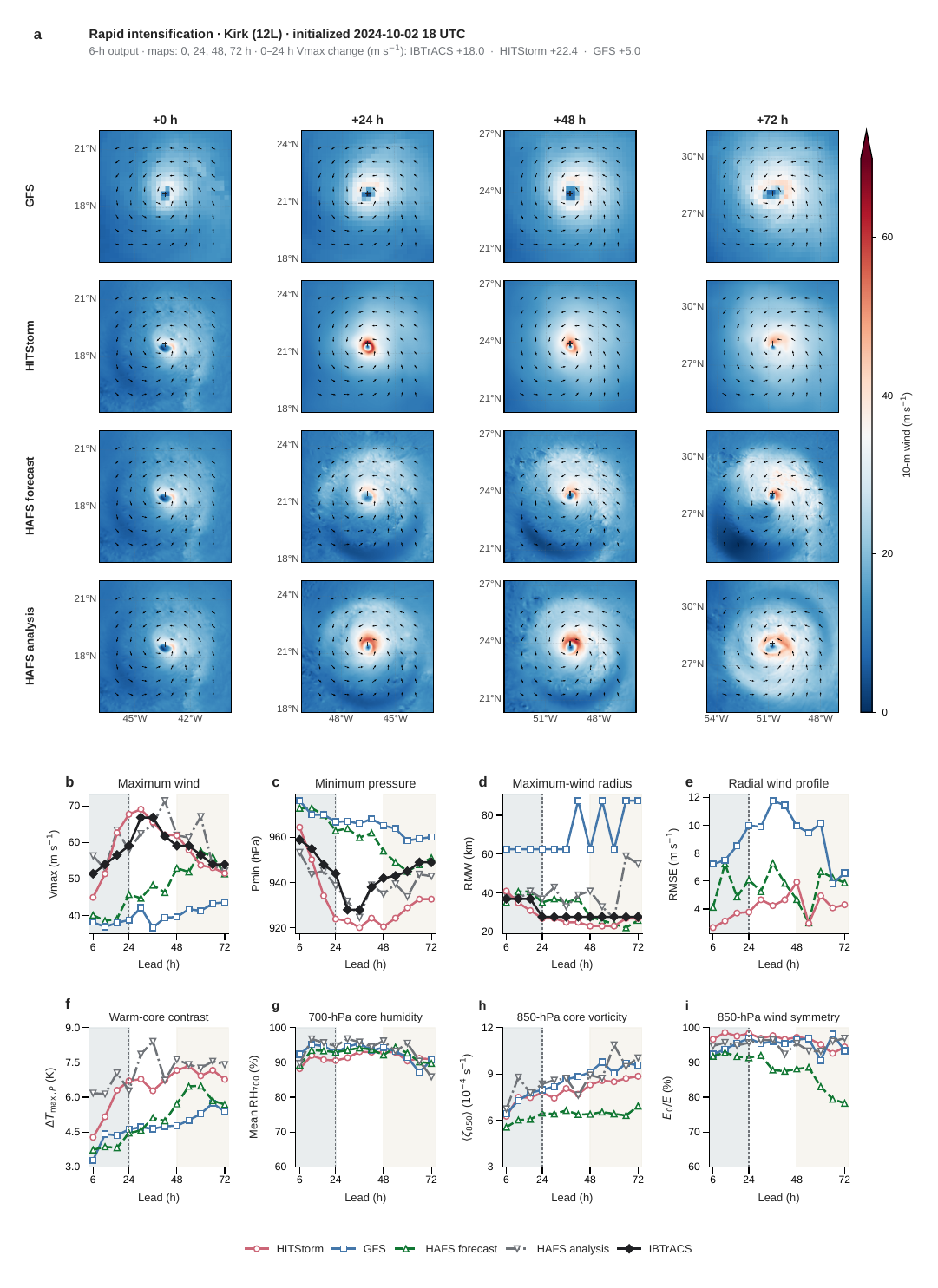}
\par\usebox{\HITCaptionBox}
\end{figure}

During the intensification of Kirk (12L) in the North Atlantic, \hitstorm{} develops a stronger, more concentrated inner-core wind band than GFS (Fig.~\ref{fig:ri_case}). Over the 24-h RI window, the IBTrACS reference maximum wind speed increased by \SI{18.0}{\metre\per\second}, compared with forecast increases of \SI{22.4}{\metre\per\second} for \hitstorm{} and \SI{5.0}{\metre\per\second} for GFS.

The resolved warm-core contrast increases overall. Across the displayed forecast sequence, \hitstorm{} has smaller mean absolute errors in warm-core contrast against HAFS analysis than either GFS or HAFS forecasts. GFS has smaller errors in core humidity, circulation and symmetry than \hitstorm{}. Core relative humidity remains high across the four fields. HAFS forecasts have weaker core circulation than the analysis and a declining axisymmetric wind-energy fraction at later leads, while GFS and \hitstorm{} retain more axisymmetric circulations.

\begin{figure}[!htbp]
\centering
\sbox{\HITCaptionBox}{\begin{minipage}{\linewidth}
\caption{Kristy rapid weakening, initialised at 06:00 UTC on 24 October 2024. (a) Forecast and HAFS analysis 10-m winds on a 768-km square about the GFS centre. Crosses mark the centre, equal-length arrows show direction, and colours show wind speed. (b--d) Maximum wind, minimum pressure and RMW, with IBTrACS references and HAFS tracker forecasts. (e) Radial-profile RMSE against HAFS analysis. (f--i) Warm-core contrast, 700-hPa relative humidity, 850-hPa relative vorticity and axisymmetric wind-energy fraction. Blue-grey shading marks the 42--66 h event window and beige shading marks leads beyond 48 h.}
\label{fig:rw_case}
\end{minipage}}
\setlength{\HITGraphicHeight}{\dimexpr\textheight-\ht\HITCaptionBox-\dp\HITCaptionBox-2\baselineskip\relax}
\includegraphics[width=0.98\linewidth,height=\HITGraphicHeight,keepaspectratio]{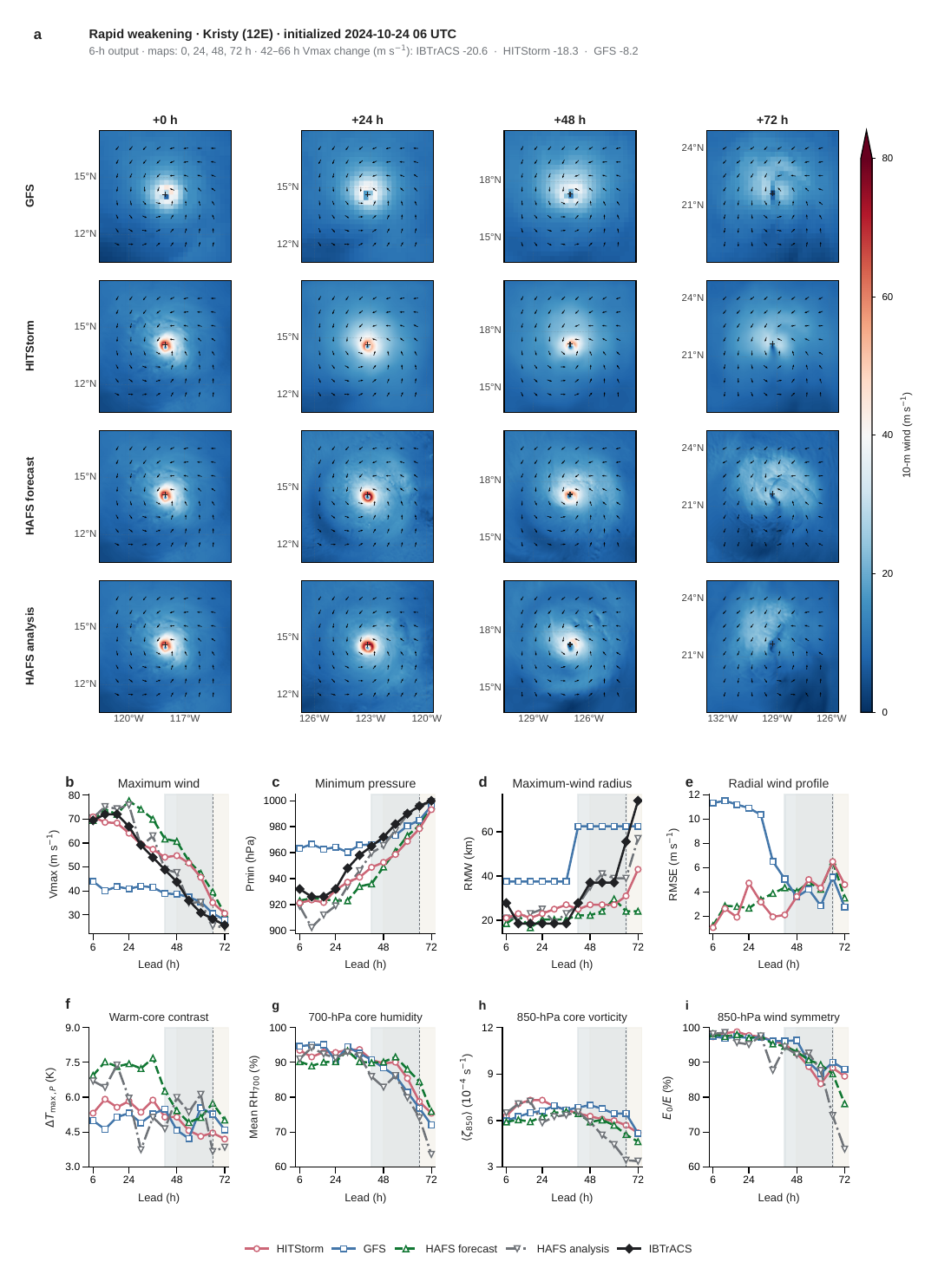}
\par\usebox{\HITCaptionBox}
\end{figure}

For Kristy (12E) in the Eastern North Pacific, the IBTrACS reference maximum wind speed decreased by \SI{20.6}{\metre\per\second} over the 42--66-h window. \hitstorm{} and GFS predicted 24-h decreases of \SI{18.3}{\metre\per\second} and \SI{8.2}{\metre\per\second}, respectively (Fig.~\ref{fig:rw_case}). \hitstorm{} reproduces the decay of strong inner-core winds, with a weakening magnitude closer to the reference values than GFS.

The weakening is accompanied by core drying, circulation decay and declining wind symmetry. At 72 h, all three forecasts retain more moisture, circulation and symmetry than HAFS analysis. The axisymmetric wind-energy fractions are approximately 86\% for \hitstorm{}, 88\% for GFS, 78\% for HAFS forecasts and 65\% for HAFS analysis. HAFS forecasts more closely reproduce the late decline in circulation and symmetry, while their core humidity remains too high. The resolved warm-core contrast weakens overall, with substantial fluctuations in the analysis. Underestimated rapid intensification in Kong-rey is examined in \suppfig{3} and \suppnote{7}.


\subsection{Overall forecast skill for rapid intensity changes}
\label{sec:results_events}

\begin{figure*}[!t]
\centering
\sbox{\HITCaptionBox}{\begin{minipage}{\linewidth}
\caption{Continuous and rapid intensity-change forecast skill against IBTrACS on samples common to HITStorm, GFS and same-initialisation HAFS forecasts. (a--c) Mean absolute errors in maximum 10-m wind speed, minimum sea-level pressure and RMW over 6--72 h. HAFS scalar values come from its operational tracker. (d,e) Rapid intensification (RI) for 24-h windows ending by 48 and 72 h. (f,g) Rapid weakening (RW) for the same ranges. RI and RW require maximum-wind changes of at least $+30$ kt and at most $-30$ kt. Higher critical success index (CSI) and probability of detection (POD), and lower false alarm ratio (FAR), indicate better skill. The two window ranges contain 2175 and 3688 windows from 44 lifecycles. HITStorm uses its initial HAFS intensity for windows starting at 0 h. Error bars show 95\% lifecycle-clustered bootstrap intervals, at alternate leads in (a--c). Beige shading marks leads beyond the 48-h training horizon. Colours and markers identify the systems.}
\label{fig:event_obs}
\label{fig:forecast_skill}
\end{minipage}}
\setlength{\HITGraphicHeight}{\dimexpr\textheight-\ht\HITCaptionBox-\dp\HITCaptionBox-2\baselineskip\relax}
\includegraphics[width=\linewidth,height=\HITGraphicHeight,keepaspectratio]{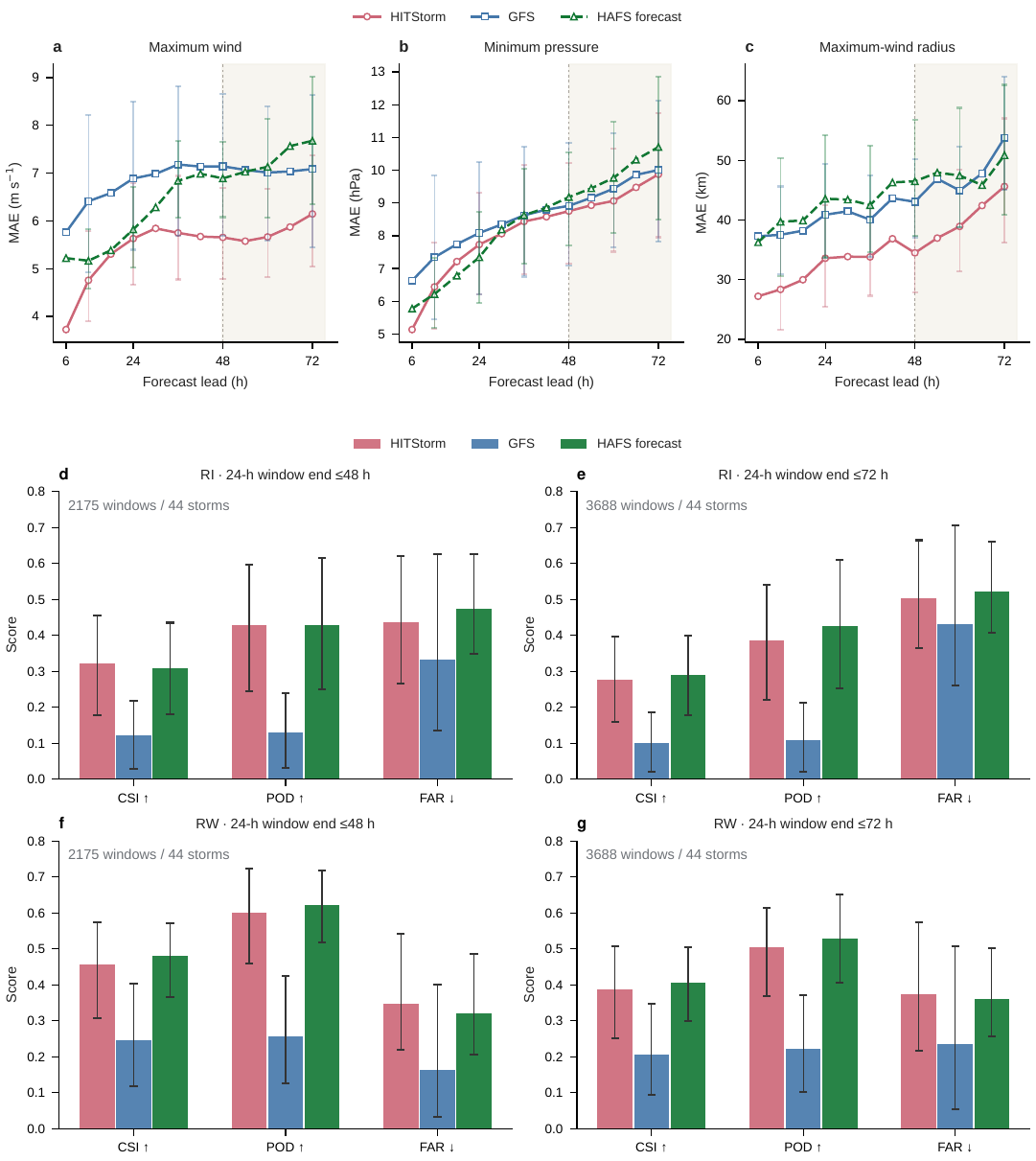}
\par\usebox{\HITCaptionBox}
\end{figure*}

Across the full 72-h forecast range, the common sample for all three forecast systems contains 3688 24-h windows from 44 storm lifecycles, including 267 RI events and 411 RW events in the IBTrACS reference record. \hitstorm{} achieves an RI CSI of 0.278, 2.8 times that of GFS. Same-initialisation HAFS forecasts have a CSI of 0.291. HITStorm's RW CSI is 0.387, 1.9 times that of GFS. HAFS forecasts have a CSI of 0.407. For both event types, the 95\% lifecycle-bootstrap intervals for \hitstorm--GFS differences exclude zero, whereas those for \hitstorm--HAFS differences include zero (Fig.~\ref{fig:event_obs}).

Within the training horizon, defined here by windows ending no later than 48 h, the common sample contains 2175 windows from 44 storm lifecycles, with 198 reference events each for RI and RW. HITStorm's RI CSI is 0.322, compared with 0.309 for same-initialisation HAFS forecasts. Their RW CSI values are 0.456 and 0.480, respectively. Relative to GFS, the HITStorm RI and RW CSI values are 2.6 and 1.9 times as high. Higher detection rates are accompanied by higher false alarm ratios relative to GFS. The full common sample for \hitstorm{} and GFS, comprising 3694 windows from 49 storm lifecycles, gives consistent results. The RI gains extend to windows ending at 54, 60 and 66 h. The final set of 48--72-h windows contains 12 reference RI events, for which neither method reaches the 30-kt threshold required for a hit.

\subsection{Intensity and storm-size forecasts}
\label{sec:results_skill}

Against IBTrACS agency reference values, \hitstorm{} reduces mean absolute errors (MAEs) in \vmaxx{} and \rmw{} by 15.5\% and 20.8\%, respectively, relative to same-initialisation HAFS forecasts over 6--72 h. Both paired intervals exclude zero (Table~\ref{tab:forecast_skill}). Relative to GFS, the corresponding reductions are 20.5\% and 18.4\%, also with paired intervals excluding zero. Within the 6--48-h training horizon, \vmaxx{} and \rmw{} errors are 12.8\% and 23.7\% lower than HAFS forecasts, and 21.8\% and 19.9\% lower than GFS. The paired \pminn{} error differences against both baselines have intervals that include zero.

Figure~\ref{fig:forecast_skill}a--c shows errors by lead time and their variability across storm lifecycles. Improvements in \vmaxx{} and \rmw{} persist beyond the training horizon, whereas improvements in central pressure are smaller. HAFS forecast RMW values in this comparison are obtained from the operational tracker, so the comparison represents product-level skill in storm size. The next section further examines radial structure against two-dimensional reference fields.

Stratification by IBTrACS intensity at the valid time shows that improvements are most pronounced for category 3--5 storms (\supptab{1}, \suppnote{1}). Relative to GFS, \hitstorm{} reduces errors in \vmaxx, \pminn, \rmw{} and the radial profile by 38.1\%--61.7\%, with all four paired intervals excluding zero. For category 1--2 storms, improved RMW coincides with increased \pminn{} error, indicating that forecast benefits in this intensity class primarily concern storm size.

\subsection{Multilevel fields and inner-core wind structure}
\label{sec:results_structure}

Across 1383 common registered fields from 132 initialisations and 26 lifecycles, the 6--72-h mean field RMSE is lower in HITStorm across all 24 output channels. Reductions are 4.9\%--13.6\% relative to GFS and 5.3\%--27.0\% relative to HAFS forecasts (\suppfig{1}, \supptab{7}, \suppnote{6}). The combined full-field NRMSE is 0.461, compared with 0.504 for GFS and 0.538 for HAFS forecasts. Both paired intervals exclude zero.

\begin{figure*}[!t]
\centering
\sbox{\HITCaptionBox}{\begin{minipage}{\linewidth}
\caption{Storm-structure errors against valid-time HAFS analysis fields for 1383 common forecasts from 132 initialisations and 26 storm lifecycles. (a) Radius of maximum wind (RMW) mean absolute error (MAE). (b) Radial wind-profile root-mean-square error (RMSE). (c) MAE of the four-quadrant 64-kt wind radii (R64). (d) Error reduction relative to GFS over 6--72 h, $100(1-E_m/E_{\mathrm{GFS}})$ for HITStorm and HAFS forecasts, using the corresponding MAE or RMSE. R34, R50 and R64 denote 34-, 50- and 64-kt wind radii. Positive bars indicate lower errors than GFS. Panels (a--c) compare HITStorm, GFS and HAFS forecasts. Error bars at alternate lead times show 95\% bootstrap intervals clustered by lifecycle. RMW uses 2-km radial bins for registered 2-km HITStorm/HAFS fields and 25-km bins for native \ang{0.25} GFS fields. Wind radii use a common azimuthal-ray operator. Line panels use linear axes with nonzero lower bounds. \forecastHorizonKey{}}
\label{fig:structure_skill}
\end{minipage}}
\setlength{\HITGraphicHeight}{\dimexpr\textheight-\ht\HITCaptionBox-\dp\HITCaptionBox-2\baselineskip\relax}
\includegraphics[width=\linewidth,height=\HITGraphicHeight,keepaspectratio]{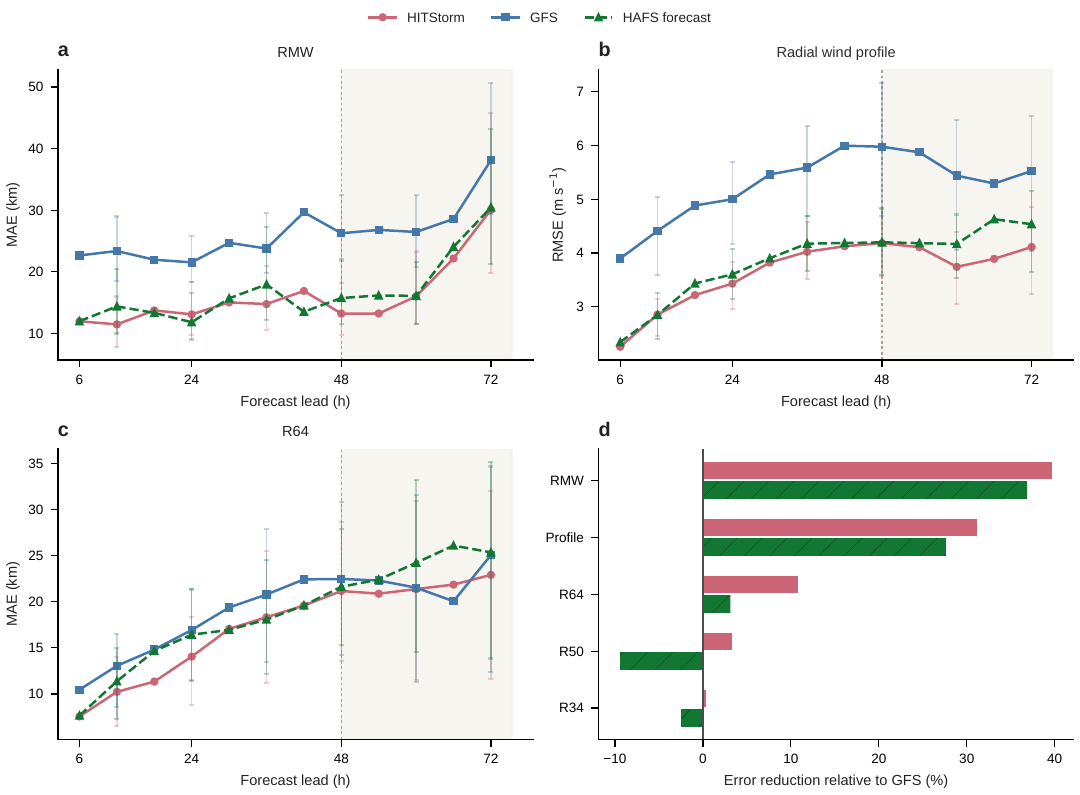}
\par\usebox{\HITCaptionBox}
\end{figure*}

Against valid-time HAFS analysis, \hitstorm{} reduces RMW MAE and radial-profile RMSE by 39.7\% and 31.2\%, respectively, relative to GFS. The corresponding errors are 15.52 km and 3.61 m s$^{-1}$ for \hitstorm{}, compared with 16.26 km and 3.80 m s$^{-1}$ for HAFS forecasts. The paired lifecycle intervals for these HITStorm--HAFS differences include zero. Both regional forecasts reduce R64 error relative to GFS (Fig.~\ref{fig:structure_skill}). HITStorm has lower R50 and gated wave-1 phase errors than HAFS forecasts, with paired intervals excluding zero (\supptab{8}, \suppnote{9}).

Skill relative to GFS remains positive for \vmaxx, \pminn, \rmw{} and the radial profile at 54--72 h (\supptab{2}, \suppnote{2}). The reduction in RMW error narrows from 49.7\% at 48 h to 21.1\% at 72 h. Wavenumber-1 phase error is similar to that of the interpolated GFS fields supplied to the model. Its reduction relative to native-grid GFS is comparable to the reduction attributable to interpolation (\supptab{3}, \suppnote{3}).

The four-field comparison for Kirk at 850 hPa and 24 h illustrates the corresponding wind and thermodynamic patterns (\suppfig{2}). Warm-core contrast and core humidity have smaller mean errors in HITStorm than in GFS. Circulation and symmetry errors are similar across the forecasts. Paired HITStorm--HAFS intervals include zero for all four core diagnostics (\suppfig{4}, \supptab{8}).

\subsection{Validation against independent SAR and airborne radar reference observations}
\label{sec:results_observations}

\begin{figure*}[!t]
\centering
\sbox{\HITCaptionBox}{\begin{minipage}{\linewidth}
\caption{Structural validation against independent synthetic aperture radar (SAR) and airborne tail Doppler radar (TDR) observations. (a--c) Mean absolute errors in SAR radial wind-speed profiles, wavenumber-1 amplitude and phase. (d--f) Mean absolute errors in azimuthal tangential-wind profiles, comparing model winds at 850, 700 and 500 hPa with TDR at approximately 1.5, 3.0 and 5.5 km, respectively. Profiles span 0.5--1.75 times the observed radius of maximum wind (RMW). Wavenumber-1 metrics use 0.75--1.25 RMW. Each panel retains pairs at 6--72 h jointly valid for HITStorm, GFS, HAFS forecasts and HAFS analysis. \observationMarkerKey{}SAR panels contain 64 pairs from 15 observation cycles and five storms. TDR panels contain 37, 40 and 45 pairs, respectively, each spanning three storms.}
\label{fig:independent_observations}
\end{minipage}}
\setlength{\HITGraphicHeight}{\dimexpr\textheight-\ht\HITCaptionBox-\dp\HITCaptionBox-2\baselineskip\relax}
\includegraphics[width=\linewidth,height=\HITGraphicHeight,keepaspectratio]{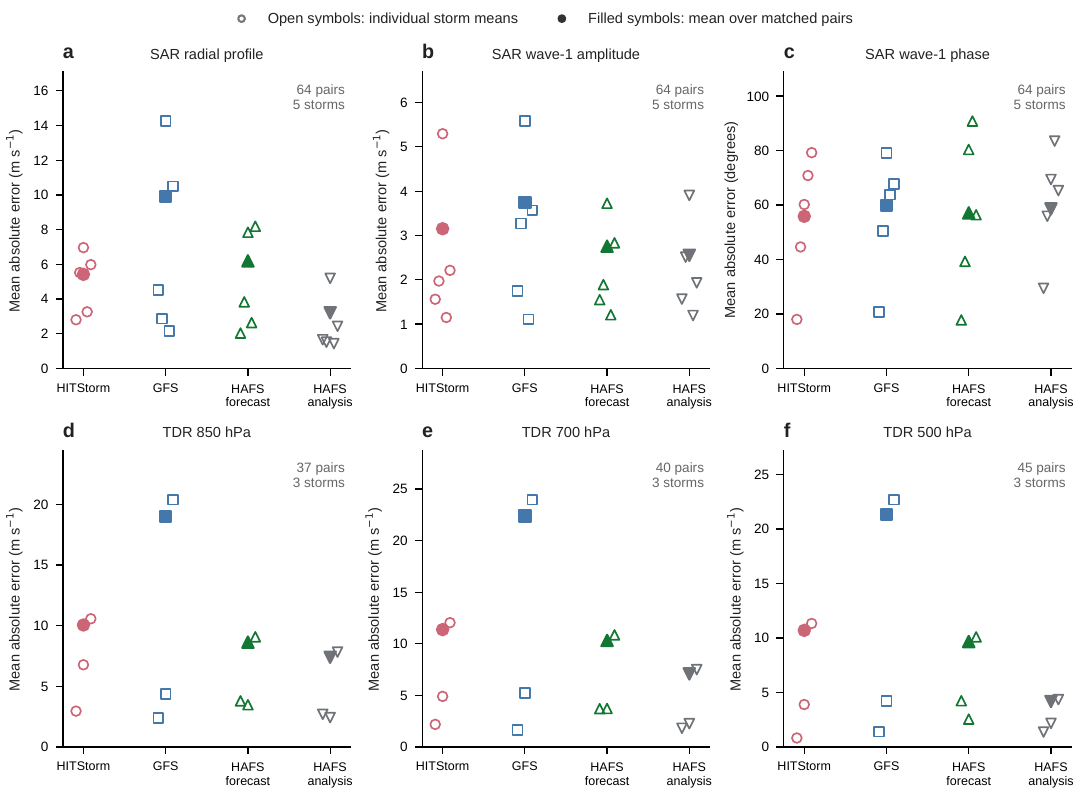}
\par\usebox{\HITCaptionBox}
\end{figure*}

Across 64 SAR forecast--observation pairs common to all four fields, \hitstorm{} reduces inner-core radial-profile error by 45.3\% and wavenumber-1 amplitude error by 15.9\% relative to GFS (Fig.~\ref{fig:independent_observations}a,b). Both improvements remain positive when each of the five storms is omitted in turn. HITStorm radial-profile MAE is 5.42 m s$^{-1}$, compared with 6.20 m s$^{-1}$ for HAFS forecasts, whereas HAFS forecasts have lower wavenumber-1 amplitude error (2.76 versus 3.15 m s$^{-1}$). Mean wavenumber-1 phase errors are similar, with substantial variation among storms (Fig.~\ref{fig:independent_observations}c, \supptab{4}).

Against TDR reference observations, HITStorm reduces radial-profile errors relative to GFS on the common samples at 850, 700 and \SI{500}{\hecto\pascal} by 47.0\%, 49.2\% and 49.9\%, respectively (Fig.~\ref{fig:independent_observations}d--f). Storm 14L accounts for most of the improvement at 850 and \SI{700}{\hecto\pascal}, whereas the improvement at \SI{500}{\hecto\pascal} remains positive when each storm is omitted in turn. HAFS forecast profile errors are 8.64, 10.32 and 9.67 m s$^{-1}$ at the three levels, compared with 10.05, 11.37 and 10.70 m s$^{-1}$ for HITStorm. HAFS analysis fields have the lowest mean errors for these radial metrics.

\subsection{Ablations of training horizon and guidance information}
\label{sec:results_ablation}

On a fixed comparison subset of 124 forecast initialisations, extending the training rollout from 6 to 48 h reduces the four continuous-variable errors by 4.9\%--10.8\% over the full 72-h evaluation (Table~\ref{tab:ablation72}). The 24-h rollout gives the lowest \vmaxx{} error and highest RI CSI, whereas the 48-h rollout gives the lowest \pminn, \rmw{} and radial-profile errors. RI skill varies non-monotonically with rollout length. The experiments compare training rollouts of 6, 12, 24 and 48 h. The 48-h rollout defines the model used in this study, and its continuous-sequence sample coverage is described in Methods.

\begin{table*}[!htbp]
  \centering
\small
\setlength{\tabcolsep}{3pt}
\renewcommand{\arraystretch}{1.12}
  \caption{\textbf{Ablation of training rollout length and synoptic-scale guidance.} Scores cover 6--72 h for 124 initialisations from 23 storm lifecycles, with 1488 common fields and 1104 valid 24-h rapid-intensity-change windows. Continuous errors use valid-time HAFS analysis fields. Rapid intensification (RI) and rapid weakening (RW) use IBTrACS reference values and changes of at least $+30$ kt or at most $-30$ kt in 24 h, respectively. Lower continuous errors and higher critical success index (CSI) indicate better performance. Both guidance configurations use a 48-h rollout, and the adopted rows represent the same model. Local-only guidance masks the synoptic branch while retaining the local inputs and backbone.}
  \label{tab:ablation72}
  \begin{tabular*}{\linewidth}{@{\extracolsep{\fill}}>{\raggedright\arraybackslash}p{4.8cm}rrrrrr@{}}
\toprule
\multicolumn{7}{@{}l}{Training rollout (h)} \\
Rollout (h) & \makecell{$V_{\max}$\\MAE} & \makecell{$P_{\min}$\\MAE} & \makecell{RMW\\MAE} & \makecell{Profile\\RMSE} & \makecell{RI\\CSI} & \makecell{RW\\CSI} \\
\midrule
6 & 8.925 & 11.891 & 18.001 & 3.975 & 0.301 & 0.409 \\
12 & 8.004 & 11.876 & 17.214 & 3.862 & 0.312 & 0.342 \\
24 & 7.699 & 11.813 & 17.042 & 3.906 & 0.357 & 0.403 \\
48 (adopted) & 7.961 & 11.010 & 16.833 & 3.782 & 0.338 & 0.355 \\
Native GFS & 11.254 & 13.794 & 26.510 & 5.318 & 0.142 & 0.235 \\
\midrule
\multicolumn{7}{@{}l}{Synoptic-scale guidance} \\
Configuration & \makecell{$V_{\max}$\\MAE} & \makecell{$P_{\min}$\\MAE} & \makecell{RMW\\MAE} & \makecell{Profile\\RMSE} & \multicolumn{2}{c@{}}{\makecell{Normalised full-field\\RMSE}} \\
\midrule
Dual-scale guidance (adopted) & 7.961 & 11.010 & 16.833 & 3.782 & \multicolumn{2}{c@{}}{0.4779} \\
Local-only guidance & 8.308 & 12.310 & 17.945 & 3.891 & \multicolumn{2}{c@{}}{0.4765} \\
\bottomrule
\end{tabular*}
  \par\smallskip
  \begin{minipage}{\linewidth}
\footnotesize\raggedright MAE, mean absolute error; RMSE, root-mean-square error; CSI, critical success index; RI, rapid intensification; RW, rapid weakening. The first four errors are in \si{\metre\per\second}, \si{\hecto\pascal}, \si{\kilo\metre} and \si{\metre\per\second}, respectively.
\end{minipage}
\end{table*}

The guidance experiments retain the same network backbone, local GFS fields, storm centres and 48-h training rollout. Removing synoptic-scale meteorological information increases errors in \vmaxx, \pminn{} and \rmw{}. The increase in \rmw{} error is \SI{1.112}{\kilo\metre}, with a 95\% paired interval of [0.523, 1.685]~\si{\kilo\metre}.

Across 992 initialisation--lead-time fields at 6--48 h, the 10-m vector-wind RMSE between the model output and local GFS input is \SI{2.670}{\metre\per\second}. This correction magnitude is 51.7\% of the HAFS analysis--GFS difference, with a directional cosine of 0.380. Against HAFS analysis, the vector-wind and sea-level pressure errors are 7.4\% and 6.4\% lower, respectively, than those of local GFS.

\section{Discussion}
\label{sec:discussion}

The guidance ablation identifies synoptic-scale inputs as a source of storm-size information beyond local GFS fields. Multistep training also improves continuous forecast errors relative to single-step training, with different rollout lengths favouring different quantities. The 24-h rollout gives better maximum-wind and RI CSI results, whereas the 48-h rollout gives lower pressure, RMW and radial-profile errors. Continuous errors retain positive skill over GFS at 54--72 h, beyond the training horizon. Longer continuous sequences reduce available training coverage, so comparisons on matched training samples would help explain the balance between rollout length and data availability.

The clearest structural gains over GFS concern radial wind profiles and compact strong-wind cores. Improvements are greater for R64 than R34 and for category 3--5 storms than for weaker systems. Category 1--2 storms combine improved RMW with increased pressure error. Against HAFS forecasts, radial-profile and core-diagnostic errors are broadly similar, while full-field errors are lower. SAR comparisons favour HITStorm for radial profiles and HAFS forecasts for asymmetry amplitude. The complex-valued SAR asymmetry error is higher in HITStorm than in GFS (\supptab{4}), and HAFS forecasts have lower TDR tangential-wind errors. Radial, azimuthal and vertical structure thus provide distinct targets for improving the predicted state.

Independent radar observations test the structure beyond the HAFS analysis reference. The available SAR and TDR samples cover five and three storms, respectively. Storm 14L contributes most TDR pairs and dominates the aggregate gains over GFS at 850 and 700 hPa. Broader storm coverage and joint verification of wind and thermodynamic structure would help establish how these gains vary through the cyclone lifecycle.

RI and RW improvements over GFS combine higher detection rates with higher false alarm ratios. The underestimated intensification and delayed strong-wind development in Kong-rey illustrate remaining amplitude and timing errors (\suppfig{3} and \suppnote{7}). Ensemble prediction and probability calibration could represent uncertainty around the event thresholds. Evaluation on an additional held-out storm season would assess the stability of this event skill.

Alternative guidance systems offer a way to examine the influence of the forecast environment. AIFS has shown better cyclone track skill than IFS~\cite{lang2024aifs}, and machine-learning-constrained Shanghai Typhoon Model forecasts improved track prediction in the Danas (2025) case~\cite{niu2026shtm}. Adapting these forecasts to the model's variables and grids would allow testing whether improved environmental and track guidance yields further gains in inner-core structure and rapid intensity-change prediction.

\section{Conclusions}
\label{sec:conclusions}

HITStorm jointly forecasts intensity changes and spatially resolved multilevel inner-core evolution across global basins. Its maximum-wind and RMW predictions improve on same-initialisation HAFS forecasts, and its registered multivariable field errors are lower. Continuous state predictions place these intensity and size forecasts within an evolving wind and thermodynamic structure. This combination provides information on both the strength and distribution of damaging winds under global forecast guidance.

\section*{Author Contributions}
X.H. conceived and led the study, designed the methodology, developed the model and research software, curated and processed the data, conducted the training and forecast experiments, performed the statistical analyses and validation, interpreted the results, prepared the figures and tables, supervised the research, and drafted and revised the manuscript. W.H. contributed to project administration, supervision and manuscript revision. X.L. contributed to resources, project administration and manuscript revision. J.Y. contributed to supervision, resources and manuscript revision. Z.N. contributed to data curation and manuscript revision. S.H. contributed to data curation and manuscript editing. H.S. and Z.H. contributed to interpretation of the results and manuscript revision. J.W. and G.H. contributed to manuscript review and editing. All authors reviewed and approved the final manuscript.

\section*{Acknowledgments}
This work was supported by the National Natural Science Foundation of China (42530402, 42192561), the Special Project--Original Exploration (Grant 42450254), the Project of State Key Laboratory of Satellite Ocean Environment Dynamics (SOEDZZ2527), and the Innovation Group Project of Southern Marine Science and Engineering Guangdong Laboratory (Zhuhai) (311024004, SML2023SP202).

\section*{Conflict of Interest}
The authors declare there are no conflicts of interest for this manuscript.

\section*{Open Research Statement}
\noindent\textbf{Data Availability Statement.}
\begingroup
\urlstyle{same}
\def\UrlBreaks{\do\/\do-\do.\do\_\do\?\do\&\do\=\do a\do b\do c\do d\do e\do f\do g\do h\do i\do j\do k\do l\do m\do n\do o\do p\do q\do r\do s\do t\do u\do v\do w\do x\do y\do z\do A\do B\do C\do D\do E\do F\do G\do H\do I\do J\do K\do L\do M\do N\do O\do P\do Q\do R\do S\do T\do U\do V\do W\do X\do Y\do Z\do 0\do 1\do 2\do 3\do 4\do 5\do 6\do 7\do 8\do 9}
The original data used in this study are publicly available from the official portals of the respective providers. IBTrACS v04r01 \cite{gahtan2024v4r01} is provided by the National Centers for Environmental Information of the United States National Oceanic and Atmospheric Administration (\datasetlink{https://www.ncei.noaa.gov/products/international-best-track-archive}{\url{https://www.ncei.noaa.gov/products/international-best-track-archive}}; dataset DOI: \datasetlink{https://doi.org/10.25921/82ty-9e16}{\url{https://doi.org/10.25921/82ty-9e16}}). The \ang{0.25} GFS and HAFS products are distributed through NOAA/NCEP NOMADS (\datasetlink{https://nomads.ncep.noaa.gov/}{\url{https://nomads.ncep.noaa.gov/}}). The historical products used here are also available through the NOAA Open Data Dissemination archives for GFS \cite{gfsarchive} (\datasetlink{https://registry.opendata.aws/noaa-gfs-bdp-pds/}{\url{https://registry.opendata.aws/noaa-gfs-bdp-pds/}}) and HAFS \cite{hafsarchive} (\datasetlink{https://registry.opendata.aws/noaa-nws-hafs/}{\url{https://registry.opendata.aws/noaa-nws-hafs/}}). The HAFS forecast comparison uses the HFSA storm atmospheric products. Tropical cyclone SAR wind fields are available from the Center for Satellite Applications and Research tropical cyclone SAR archive \cite{starsararchive} (\datasetlink{https://www.star.nesdis.noaa.gov/socd/mecb/sar/sarwinds_tropical.php}{\url{https://www.star.nesdis.noaa.gov/socd/mecb/sar/sarwinds_tropical.php}}). Airborne Doppler radar observations are from the NOAA/AOML 2020--2024 merged TC-RADAR v3m analyses. The public v3m release includes swath files and documentation \cite{tcradararchive}. The NetCDF subset used in Figure~\ref{fig:independent_observations}d--f is in the \path{data/tdr/} folder of the HITStorm archive deposited on Zenodo \cite{hitstormarchive}. It contains 11 matched radar analyses from three storms at 1.5, 3.0 and 5.5 km. The numerical records underlying the figures and tables are included in the archive under CC BY 4.0.
\endgroup

\noindent\textbf{Software Availability Statement.}
\begingroup
\urlstyle{same}
\def\UrlBreaks{\do\/\do-\do.\do\_\do\?\do\&\do\=\do a\do b\do c\do d\do e\do f\do g\do h\do i\do j\do k\do l\do m\do n\do o\do p\do q\do r\do s\do t\do u\do v\do w\do x\do y\do z\do A\do B\do C\do D\do E\do F\do G\do H\do I\do J\do K\do L\do M\do N\do O\do P\do Q\do R\do S\do T\do U\do V\do W\do X\do Y\do Z\do 0\do 1\do 2\do 3\do 4\do 5\do 6\do 7\do 8\do 9}
The code used in this study has been deposited on Zenodo~\cite{hitstormarchive}.
\endgroup

\RaggedRight
\bibliography{references}

\begin{thebibliography}{}

\bibitem [\protect \citeauthoryear {%
Abdi%
\ \protect \BOthers {.}}{%
Abdi%
\ \protect \BOthers {.}}{%
{\protect \APACyear {2026}}%
}]{%
abdi2026hrrrcast}
\APACinsertmetastar {%
abdi2026hrrrcast}%
\begin{APACrefauthors}%
Abdi, D.%
, Jankov, I.%
, Madden, P.%
, Vargas, V.%
, Smith, T\BPBI A.%
, Frolov, S.%
\BDBL {}Potvin, C.%
\end{APACrefauthors}%
\unskip\
\newblock
\APACrefYearMonthDay{2026}{}{}.
\newblock
{\BBOQ}\APACrefatitle {{HRRRCast}: A Data-Driven Emulator for Regional Weather
  Forecasting at Convection-Allowing Scales} {{HRRRCast}: A data-driven
  emulator for regional weather forecasting at convection-allowing
  scales}.{\BBCQ}
\newblock
\APACjournalVolNumPages{Artificial Intelligence for the Earth
  Systems}{5}{2}{250061}.
\newblock
\begin{APACrefDOI} \doi{10.1175/AIES-D-25-0061.1} \end{APACrefDOI}
\PrintBackRefs{\CurrentBib}

\bibitem [\protect \citeauthoryear {%
Alet%
\ \protect \BOthers {.}}{%
Alet%
\ \protect \BOthers {.}}{%
{\protect \APACyear {2026}}%
}]{%
alet2026wnc}
\APACinsertmetastar {%
alet2026wnc}%
\begin{APACrefauthors}%
Alet, F.%
, Andersson, T\BPBI R.%
, Price, I.%
, Markou, S.%
, El-Kadi, A.%
, Masters, D.%
\BDBL {}Battaglia, P.%
\end{APACrefauthors}%
\unskip\
\newblock
\APACrefYearMonthDay{2026}{}{}.
\newblock
{\BBOQ}\APACrefatitle {Operational Tropical Cyclone Forecasting with {AI}}
  {Operational tropical cyclone forecasting with {AI}}.{\BBCQ}
\newblock
\APACjournalVolNumPages{Nature}{}{}{}.
\newblock
\APACrefnote{Advance online publication}
\newblock
\begin{APACrefDOI} \doi{10.1038/s41586-026-10953-2} \end{APACrefDOI}
\PrintBackRefs{\CurrentBib}

\bibitem [\protect \citeauthoryear {%
Alvey%
, Fischer%
, Reasor%
, Zawislak%
\BCBL {}\ \BBA {} Rogers%
}{%
Alvey%
\ \protect \BOthers {.}}{%
{\protect \APACyear {2022}}%
}]{%
alvey2022dorian}
\APACinsertmetastar {%
alvey2022dorian}%
\begin{APACrefauthors}%
Alvey, G\BPBI R.%
, Fischer, M.%
, Reasor, P.%
, Zawislak, J.%
\BCBL {}\ \BBA {} Rogers, R.%
\end{APACrefauthors}%
\unskip\
\newblock
\APACrefYearMonthDay{2022}{}{}.
\newblock
{\BBOQ}\APACrefatitle {Observed Processes Underlying the Favorable Vortex
  Repositioning Early in the Development of Hurricane Dorian (2019)} {Observed
  processes underlying the favorable vortex repositioning early in the
  development of hurricane dorian (2019)}.{\BBCQ}
\newblock
\APACjournalVolNumPages{Monthly Weather Review}{150}{}{193--213}.
\newblock
\begin{APACrefDOI} \doi{10.1175/MWR-D-21-0069.1} \end{APACrefDOI}
\PrintBackRefs{\CurrentBib}

\bibitem [\protect \citeauthoryear {%
Bi%
\ \protect \BOthers {.}}{%
Bi%
\ \protect \BOthers {.}}{%
{\protect \APACyear {2023}}%
}]{%
bi2023pangu}
\APACinsertmetastar {%
bi2023pangu}%
\begin{APACrefauthors}%
Bi, K.%
, Xie, L.%
, Zhang, H.%
, Chen, X.%
, Gu, X.%
\BCBL {}\ \BBA {} Tian, Q.%
\end{APACrefauthors}%
\unskip\
\newblock
\APACrefYearMonthDay{2023}{}{}.
\newblock
{\BBOQ}\APACrefatitle {Accurate Medium-Range Global Weather Forecasting with 3D
  Neural Networks} {Accurate medium-range global weather forecasting with 3d
  neural networks}.{\BBCQ}
\newblock
\APACjournalVolNumPages{Nature}{619}{}{533--538}.
\newblock
\begin{APACrefDOI} \doi{10.1038/s41586-023-06185-3} \end{APACrefDOI}
\PrintBackRefs{\CurrentBib}

\bibitem [\protect \citeauthoryear {%
Bodnar%
\ \protect \BOthers {.}}{%
Bodnar%
\ \protect \BOthers {.}}{%
{\protect \APACyear {2025}}%
}]{%
bodnar2025aurora}
\APACinsertmetastar {%
bodnar2025aurora}%
\begin{APACrefauthors}%
Bodnar, C.%
, Bruinsma, W\BPBI P.%
, Lucic, A.%
, Stanley, M.%
, Allen, A.%
, Brandstetter, J.%
\BDBL {}Perdikaris, P.%
\end{APACrefauthors}%
\unskip\
\newblock
\APACrefYearMonthDay{2025}{}{}.
\newblock
{\BBOQ}\APACrefatitle {A Foundation Model for the Earth System} {A foundation
  model for the earth system}.{\BBCQ}
\newblock
\APACjournalVolNumPages{Nature}{641}{}{1180--1187}.
\newblock
\begin{APACrefDOI} \doi{10.1038/s41586-025-09005-y} \end{APACrefDOI}
\PrintBackRefs{\CurrentBib}

\bibitem [\protect \citeauthoryear {%
Bolton%
}{%
Bolton%
}{%
{\protect \APACyear {1980}}%
}]{%
bolton1980}
\APACinsertmetastar {%
bolton1980}%
\begin{APACrefauthors}%
Bolton, D.%
\end{APACrefauthors}%
\unskip\
\newblock
\APACrefYearMonthDay{1980}{}{}.
\newblock
{\BBOQ}\APACrefatitle {The Computation of Equivalent Potential Temperature}
  {The computation of equivalent potential temperature}.{\BBCQ}
\newblock
\APACjournalVolNumPages{Monthly Weather Review}{108}{7}{1046--1053}.
\newblock
\begin{APACrefDOI} \doi{10.1175/1520-0493(1980)108<1046:TCOEPT>2.0.CO;2}
  \end{APACrefDOI}
\PrintBackRefs{\CurrentBib}

\bibitem [\protect \citeauthoryear {%
DeMaria%
, Franklin%
, Onderlinde%
\BCBL {}\ \BBA {} Kaplan%
}{%
DeMaria%
\ \protect \BOthers {.}}{%
{\protect \APACyear {2021}}%
}]{%
demaria2021ri}
\APACinsertmetastar {%
demaria2021ri}%
\begin{APACrefauthors}%
DeMaria, M.%
, Franklin, J\BPBI L.%
, Onderlinde, M\BPBI J.%
\BCBL {}\ \BBA {} Kaplan, J.%
\end{APACrefauthors}%
\unskip\
\newblock
\APACrefYearMonthDay{2021}{}{}.
\newblock
{\BBOQ}\APACrefatitle {Operational Forecasting of Tropical Cyclone Rapid
  Intensification at the National Hurricane Center} {Operational forecasting of
  tropical cyclone rapid intensification at the national hurricane
  center}.{\BBCQ}
\newblock
\APACjournalVolNumPages{Atmosphere}{12}{6}{683}.
\newblock
\begin{APACrefDOI} \doi{10.3390/atmos12060683} \end{APACrefDOI}
\PrintBackRefs{\CurrentBib}

\bibitem [\protect \citeauthoryear {%
M.~Fischer%
}{%
M.~Fischer%
}{%
{\protect \APACyear {2025}}%
}]{%
tcradararchive}
\APACinsertmetastar {%
tcradararchive}%
\begin{APACrefauthors}%
Fischer, M.%
\end{APACrefauthors}%
\unskip\
\newblock
\APACrefYearMonthDay{2025}{}{}.
\newblock
\APACrefbtitle {{TC-RADAR v3m data files}.} {{TC-RADAR v3m data files}.}
\newblock
\APAChowpublished {[Data set]. Zenodo}.
\newblock
\APACrefnote{\datasetlink{https://doi.org/10.5281/zenodo.17674507}{https://doi.org/10.5281/zenodo.17674507}}
\PrintBackRefs{\CurrentBib}

\bibitem [\protect \citeauthoryear {%
M\BPBI S.~Fischer%
, Reasor%
, Rogers%
\BCBL {}\ \BBA {} Gamache%
}{%
M\BPBI S.~Fischer%
\ \protect \BOthers {.}}{%
{\protect \APACyear {2022}}%
}]{%
fischer2022tcradar}
\APACinsertmetastar {%
fischer2022tcradar}%
\begin{APACrefauthors}%
Fischer, M\BPBI S.%
, Reasor, P\BPBI D.%
, Rogers, R\BPBI F.%
\BCBL {}\ \BBA {} Gamache, J\BPBI F.%
\end{APACrefauthors}%
\unskip\
\newblock
\APACrefYearMonthDay{2022}{}{}.
\newblock
{\BBOQ}\APACrefatitle {An Analysis of Tropical Cyclone Vortex and Convective
  Characteristics in Relation to Storm Intensity Using a Novel Airborne Doppler
  Radar Database} {An analysis of tropical cyclone vortex and convective
  characteristics in relation to storm intensity using a novel airborne doppler
  radar database}.{\BBCQ}
\newblock
\APACjournalVolNumPages{Monthly Weather Review}{150}{}{2255--2278}.
\newblock
\begin{APACrefDOI} \doi{10.1175/MWR-D-21-0223.1} \end{APACrefDOI}
\PrintBackRefs{\CurrentBib}

\bibitem [\protect \citeauthoryear {%
M\BPBI S.~Fischer%
, Rogers%
, Reasor%
\BCBL {}\ \BBA {} Dunion%
}{%
M\BPBI S.~Fischer%
\ \protect \BOthers {.}}{%
{\protect \APACyear {2024}}%
}]{%
fischer2024tilt}
\APACinsertmetastar {%
fischer2024tilt}%
\begin{APACrefauthors}%
Fischer, M\BPBI S.%
, Rogers, R\BPBI F.%
, Reasor, P\BPBI D.%
\BCBL {}\ \BBA {} Dunion, J\BPBI P.%
\end{APACrefauthors}%
\unskip\
\newblock
\APACrefYearMonthDay{2024}{}{}.
\newblock
{\BBOQ}\APACrefatitle {An Observational Analysis of the Relationship between
  Tropical Cyclone Vortex Tilt, Precipitation Structure, and Intensity Change}
  {An observational analysis of the relationship between tropical cyclone
  vortex tilt, precipitation structure, and intensity change}.{\BBCQ}
\newblock
\APACjournalVolNumPages{Monthly Weather Review}{152}{}{203--225}.
\newblock
\begin{APACrefDOI} \doi{10.1175/MWR-D-23-0089.1} \end{APACrefDOI}
\PrintBackRefs{\CurrentBib}

\bibitem [\protect \citeauthoryear {%
Gahtan%
\ \protect \BOthers {.}}{%
Gahtan%
\ \protect \BOthers {.}}{%
{\protect \APACyear {2024}}%
}]{%
gahtan2024v4r01}
\APACinsertmetastar {%
gahtan2024v4r01}%
\begin{APACrefauthors}%
Gahtan, J.%
, Knapp, K\BPBI R.%
, Schreck, C\BPBI J., III%
, Diamond, H\BPBI J.%
, Kossin, J\BPBI P.%
\BCBL {}\ \BBA {} Kruk, M\BPBI C.%
\end{APACrefauthors}%
\unskip\
\newblock
\APACrefYearMonthDay{2024}{}{}.
\newblock
\APACrefbtitle {{International Best Track Archive for Climate Stewardship
  (IBTrACS) Project, Version 4r01}.} {{International Best Track Archive for
  Climate Stewardship (IBTrACS) Project, Version 4r01}.}
\newblock
\APAChowpublished {[Data set]. NOAA National Centers for Environmental
  Information}.
\newblock
\begin{APACrefURL} \url{https://doi.org/10.25921/82ty-9e16} \end{APACrefURL}
\newblock
\begin{APACrefDOI} \doi{10.25921/82ty-9e16} \end{APACrefDOI}
\PrintBackRefs{\CurrentBib}

\bibitem [\protect \citeauthoryear {%
Gopalakrishnan%
\ \protect \BOthers {.}}{%
Gopalakrishnan%
\ \protect \BOthers {.}}{%
{\protect \APACyear {2011}}%
}]{%
gopalakrishnan2011hwrf}
\APACinsertmetastar {%
gopalakrishnan2011hwrf}%
\begin{APACrefauthors}%
Gopalakrishnan, S\BPBI G.%
, Marks, F.%
, Zhang, X.%
, Bao, J\BHBI W.%
, Yeh, K\BHBI S.%
\BCBL {}\ \BBA {} Atlas, R.%
\end{APACrefauthors}%
\unskip\
\newblock
\APACrefYearMonthDay{2011}{}{}.
\newblock
{\BBOQ}\APACrefatitle {The Experimental {HWRF} System: A Study on the Influence
  of Horizontal Resolution on the Structure and Intensity Changes in Tropical
  Cyclones Using an Idealized Framework} {The experimental {HWRF} system: A
  study on the influence of horizontal resolution on the structure and
  intensity changes in tropical cyclones using an idealized framework}.{\BBCQ}
\newblock
\APACjournalVolNumPages{Monthly Weather Review}{139}{6}{1762--1784}.
\newblock
\begin{APACrefDOI} \doi{10.1175/2010MWR3535.1} \end{APACrefDOI}
\PrintBackRefs{\CurrentBib}

\bibitem [\protect \citeauthoryear {%
Han%
, Li%
, Niu%
\BCBL {}\ \protect \BOthers {.}}{%
Han%
, Li%
, Niu%
\BCBL {}\ \protect \BOthers {.}}{%
{\protect \APACyear {2026}}%
}]{%
han2026diffusion}
\APACinsertmetastar {%
han2026diffusion}%
\begin{APACrefauthors}%
Han, X.%
, Li, X.%
, Niu, Z.%
, Yang, J.%
, Han, G.%
, Wang, J.%
\BDBL {}Chen, D.%
\end{APACrefauthors}%
\unskip\
\newblock
\APACrefYearMonthDay{2026}{}{}.
\newblock
{\BBOQ}\APACrefatitle {Physics-Guided Score-Based Diffusion for 3D
  Reconstruction of Tropical Cyclones From Sparse Observations} {Physics-guided
  score-based diffusion for 3d reconstruction of tropical cyclones from sparse
  observations}.{\BBCQ}
\newblock
\APACjournalVolNumPages{npj Climate and Atmospheric Science}{9}{}{134}.
\newblock
\begin{APACrefDOI} \doi{10.1038/s41612-026-01413-9} \end{APACrefDOI}
\PrintBackRefs{\CurrentBib}

\bibitem [\protect \citeauthoryear {%
Han%
, Li%
, Yang%
, Han%
\BCBL {}\ \protect \BOthers {.}}{%
Han%
, Li%
, Yang%
, Han%
\BCBL {}\ \protect \BOthers {.}}{%
{\protect \APACyear {2026}}%
}]{%
han2026qifeng}
\APACinsertmetastar {%
han2026qifeng}%
\begin{APACrefauthors}%
Han, X.%
, Li, X.%
, Yang, J.%
, Han, G.%
, Niu, Z.%
, Huang, W.%
\BDBL {}Tao, W.%
\end{APACrefauthors}%
\unskip\
\newblock
\APACrefYearMonthDay{2026}{}{}.
\newblock
{\BBOQ}\APACrefatitle {Near Real Time Reconstruction of Multilevel Tropical
  Cyclone Wind Fields at Hurricane Resolving Scales} {Near real time
  reconstruction of multilevel tropical cyclone wind fields at hurricane
  resolving scales}.{\BBCQ}
\newblock
\APACjournalVolNumPages{Communications Earth \& Environment}{}{}{}.
\newblock
\begin{APACrefDOI} \doi{10.1038/s43247-026-04261-w} \end{APACrefDOI}
\PrintBackRefs{\CurrentBib}

\bibitem [\protect \citeauthoryear {%
Han%
, Li%
, Yang%
, Niu%
\BCBL {}\ \protect \BOthers {.}}{%
Han%
, Li%
, Yang%
, Niu%
\BCBL {}\ \protect \BOthers {.}}{%
{\protect \APACyear {2026}}%
}]{%
hanjames}
\APACinsertmetastar {%
hanjames}%
\begin{APACrefauthors}%
Han, X.%
, Li, X.%
, Yang, J.%
, Niu, Z.%
, Han, G.%
, Fu, N.%
\BDBL {}Chen, D.%
\end{APACrefauthors}%
\unskip\
\newblock
\APACrefYearMonthDay{2026}{}{}.
\newblock
{\BBOQ}\APACrefatitle {Diffusion-Based Reconstruction of {Western North
  Pacific} Surface Winds From {CYGNSS} for Tropical Cyclone Analysis}
  {Diffusion-based reconstruction of {Western North Pacific} surface winds from
  {CYGNSS} for tropical cyclone analysis}.{\BBCQ}
\newblock
\APACjournalVolNumPages{Journal of Advances in Modeling Earth
  Systems}{18}{10}{e2026MS005911}.
\newblock
\begin{APACrefDOI} \doi{10.1029/2026MS005911} \end{APACrefDOI}
\PrintBackRefs{\CurrentBib}

\bibitem [\protect \citeauthoryear {%
Han%
, Li%
, Yang%
, Tao%
\BCBL {}\ \protect \BOthers {.}}{%
Han%
, Li%
, Yang%
, Tao%
\BCBL {}\ \protect \BOthers {.}}{%
{\protect \APACyear {2025}}%
}]{%
han2025fy}
\APACinsertmetastar {%
han2025fy}%
\begin{APACrefauthors}%
Han, X.%
, Li, X.%
, Yang, J.%
, Tao, W.%
, Han, G.%
, Wang, J.%
\BDBL {}Li, W.%
\end{APACrefauthors}%
\unskip\
\newblock
\APACrefYearMonthDay{2025}{}{}.
\newblock
{\BBOQ}\APACrefatitle {Evaluation and Deep Learning-Based Calibration of
  Nearshore Sea Surface Wind Speeds From {FY-3E GNOS-II} and {Tianmu-1}
  Missions} {Evaluation and deep learning-based calibration of nearshore sea
  surface wind speeds from {FY-3E GNOS-II} and {Tianmu-1} missions}.{\BBCQ}
\newblock
\APACjournalVolNumPages{Geo-spatial Information Science}{28}{6}{2709--2720}.
\newblock
\begin{APACrefDOI} \doi{10.1080/10095020.2024.2441473} \end{APACrefDOI}
\PrintBackRefs{\CurrentBib}

\bibitem [\protect \citeauthoryear {%
Han%
, Li%
, Yang%
, Tao%
\BCBL {}\ \BBA {} Wang%
}{%
Han%
\ \protect \BOthers {.}}{%
{\protect \APACyear {2024}}%
}]{%
han2024fy}
\APACinsertmetastar {%
han2024fy}%
\begin{APACrefauthors}%
Han, X.%
, Li, X.%
, Yang, J.%
, Tao, W.%
\BCBL {}\ \BBA {} Wang, Y.%
\end{APACrefauthors}%
\unskip\
\newblock
\APACrefYearMonthDay{2024}{}{}.
\newblock
{\BBOQ}\APACrefatitle {Evaluating {FY-3E GNOS-II} Global Wind Product for
  Nearshore and Open Ocean: A Study Utilizing {NDBC} and {TAO/TRITON} Buoy
  Data} {Evaluating {FY-3E GNOS-II} global wind product for nearshore and open
  ocean: A study utilizing {NDBC} and {TAO/TRITON} buoy data}.{\BBCQ}
\newblock
\BIn{} \APACrefbtitle {{IGARSS} 2024 -- 2024 {IEEE} International Geoscience
  and Remote Sensing Symposium} {{IGARSS} 2024 -- 2024 {IEEE} international
  geoscience and remote sensing symposium}\ (\BPGS\ 6372--6375).
\newblock
\APACaddressPublisher{}{{IEEE}}.
\newblock
\begin{APACrefDOI} \doi{10.1109/IGARSS53475.2024.10641681} \end{APACrefDOI}
\PrintBackRefs{\CurrentBib}

\bibitem [\protect \citeauthoryear {%
Han%
, Li%
, Yang%
, Wang%
\BCBL {}\ \protect \BOthers {.}}{%
Han%
, Li%
, Yang%
, Wang%
\BCBL {}\ \protect \BOthers {.}}{%
{\protect \APACyear {2025}}%
}]{%
han2025dropsonde}
\APACinsertmetastar {%
han2025dropsonde}%
\begin{APACrefauthors}%
Han, X.%
, Li, X.%
, Yang, J.%
, Wang, J.%
, Han, G.%
, Tao, W.%
\BCBL {}\ \BBA {} Aouf, L.%
\end{APACrefauthors}%
\unskip\
\newblock
\APACrefYearMonthDay{2025}{}{}.
\newblock
{\BBOQ}\APACrefatitle {Tropical Cyclone Multi-Level Wind-Speed Structure
  Reconstruction From Sparse Dropsonde Data via Adversarial Learning} {Tropical
  cyclone multi-level wind-speed structure reconstruction from sparse dropsonde
  data via adversarial learning}.{\BBCQ}
\newblock
\APACjournalVolNumPages{Geophysical Research Letters}{52}{16}{e2024GL110661}.
\newblock
\begin{APACrefDOI} \doi{10.1029/2024GL110661} \end{APACrefDOI}
\PrintBackRefs{\CurrentBib}

\bibitem [\protect \citeauthoryear {%
Han%
\ \protect \BOthers {.}}{%
Han%
\ \protect \BOthers {.}}{%
{\protect \APACyear {2023}}%
}]{%
han2023sar}
\APACinsertmetastar {%
han2023sar}%
\begin{APACrefauthors}%
Han, X.%
, Li, X.%
, Yang, J.%
, Wang, J.%
, Zheng, G.%
, Ren, L.%
\BDBL {}Xiao, Q.%
\end{APACrefauthors}%
\unskip\
\newblock
\APACrefYearMonthDay{2023}{}{}.
\newblock
{\BBOQ}\APACrefatitle {Dual-Level Contextual Attention Generative Adversarial
  Network for Reconstructing {SAR} Wind Speeds in Tropical Cyclones}
  {Dual-level contextual attention generative adversarial network for
  reconstructing {SAR} wind speeds in tropical cyclones}.{\BBCQ}
\newblock
\APACjournalVolNumPages{Remote Sensing}{15}{9}{2454}.
\newblock
\begin{APACrefDOI} \doi{10.3390/rs15092454} \end{APACrefDOI}
\PrintBackRefs{\CurrentBib}

\bibitem [\protect \citeauthoryear {%
Han%
, Niu%
\BCBL {}\ \protect \BOthers {.}}{%
Han%
, Niu%
\BCBL {}\ \protect \BOthers {.}}{%
{\protect \APACyear {2026}}%
}]{%
hitstormarchive}
\APACinsertmetastar {%
hitstormarchive}%
\begin{APACrefauthors}%
Han, X.%
, Niu, Z.%
, Huang, W.%
, Huang, S.%
, Sun, H.%
, Huo, Z.%
\BDBL {}Yang, J.%
\end{APACrefauthors}%
\unskip\
\newblock
\APACrefYearMonthDay{2026}{}{}.
\newblock
\APACrefbtitle {{HITStorm: Related code and materials (Version 1.0.0)}.}
  {{HITStorm: Related code and materials (Version 1.0.0)}.}
\newblock
\APAChowpublished {[Data set and evaluation software]. Zenodo}.
\PrintBackRefs{\CurrentBib}

\bibitem [\protect \citeauthoryear {%
Kaplan%
\ \BBA {} DeMaria%
}{%
Kaplan%
\ \BBA {} DeMaria%
}{%
{\protect \APACyear {2003}}%
}]{%
kaplan2003ri}
\APACinsertmetastar {%
kaplan2003ri}%
\begin{APACrefauthors}%
Kaplan, J.%
\BCBT {}\ \BBA {} DeMaria, M.%
\end{APACrefauthors}%
\unskip\
\newblock
\APACrefYearMonthDay{2003}{}{}.
\newblock
{\BBOQ}\APACrefatitle {Large-Scale Characteristics of Rapidly Intensifying
  Tropical Cyclones in the North Atlantic Basin} {Large-scale characteristics
  of rapidly intensifying tropical cyclones in the north atlantic
  basin}.{\BBCQ}
\newblock
\APACjournalVolNumPages{Weather and Forecasting}{18}{6}{1093--1108}.
\newblock
\begin{APACrefDOI} \doi{10.1175/1520-0434(2003)018<1093:LCORIT>2.0.CO;2}
  \end{APACrefDOI}
\PrintBackRefs{\CurrentBib}

\bibitem [\protect \citeauthoryear {%
Knapp%
, Kruk%
, Levinson%
, Diamond%
\BCBL {}\ \BBA {} Neumann%
}{%
Knapp%
\ \protect \BOthers {.}}{%
{\protect \APACyear {2010}}%
}]{%
knapp2010ibtracs}
\APACinsertmetastar {%
knapp2010ibtracs}%
\begin{APACrefauthors}%
Knapp, K\BPBI R.%
, Kruk, M\BPBI C.%
, Levinson, D\BPBI H.%
, Diamond, H\BPBI J.%
\BCBL {}\ \BBA {} Neumann, C\BPBI J.%
\end{APACrefauthors}%
\unskip\
\newblock
\APACrefYearMonthDay{2010}{}{}.
\newblock
{\BBOQ}\APACrefatitle {The International Best Track Archive for Climate
  Stewardship ({IBTrACS}): Unifying Tropical Cyclone Data} {The international
  best track archive for climate stewardship ({IBTrACS}): Unifying tropical
  cyclone data}.{\BBCQ}
\newblock
\APACjournalVolNumPages{Bulletin of the American Meteorological
  Society}{91}{3}{363--376}.
\newblock
\begin{APACrefDOI} \doi{10.1175/2009BAMS2755.1} \end{APACrefDOI}
\PrintBackRefs{\CurrentBib}

\bibitem [\protect \citeauthoryear {%
Kurth%
\ \protect \BOthers {.}}{%
Kurth%
\ \protect \BOthers {.}}{%
{\protect \APACyear {2023}}%
}]{%
kurth2023fourcastnet}
\APACinsertmetastar {%
kurth2023fourcastnet}%
\begin{APACrefauthors}%
Kurth, T.%
, Subramanian, S.%
, Harrington, P.%
, Pathak, J.%
, Mardani, M.%
, Hall, D.%
\BDBL {}Anandkumar, A.%
\end{APACrefauthors}%
\unskip\
\newblock
\APACrefYearMonthDay{2023}{}{}.
\newblock
{\BBOQ}\APACrefatitle {{FourCastNet}: Accelerating Global High-Resolution
  Weather Forecasting Using Adaptive Fourier Neural Operators} {{FourCastNet}:
  Accelerating global high-resolution weather forecasting using adaptive
  fourier neural operators}.{\BBCQ}
\newblock
\BIn{} \APACrefbtitle {Proceedings of the Platform for Advanced Scientific
  Computing Conference} {Proceedings of the platform for advanced scientific
  computing conference}\ (\BPGS\ 1--11).
\newblock
\APACaddressPublisher{}{Association for Computing Machinery}.
\newblock
\begin{APACrefDOI} \doi{10.1145/3592979.3593412} \end{APACrefDOI}
\PrintBackRefs{\CurrentBib}

\bibitem [\protect \citeauthoryear {%
Lam%
\ \protect \BOthers {.}}{%
Lam%
\ \protect \BOthers {.}}{%
{\protect \APACyear {2023}}%
}]{%
lam2023graphcast}
\APACinsertmetastar {%
lam2023graphcast}%
\begin{APACrefauthors}%
Lam, R.%
, Sanchez-Gonzalez, A.%
, Willson, M.%
, Wirnsberger, P.%
, Fortunato, M.%
, Alet, F.%
\BDBL {}Battaglia, P.%
\end{APACrefauthors}%
\unskip\
\newblock
\APACrefYearMonthDay{2023}{}{}.
\newblock
{\BBOQ}\APACrefatitle {Learning Skillful Medium-Range Global Weather
  Forecasting} {Learning skillful medium-range global weather
  forecasting}.{\BBCQ}
\newblock
\APACjournalVolNumPages{Science}{382}{6677}{1416--1421}.
\newblock
\begin{APACrefDOI} \doi{10.1126/science.adi2336} \end{APACrefDOI}
\PrintBackRefs{\CurrentBib}

\bibitem [\protect \citeauthoryear {%
Lang%
\ \protect \BOthers {.}}{%
Lang%
\ \protect \BOthers {.}}{%
{\protect \APACyear {2024}}%
}]{%
lang2024aifs}
\APACinsertmetastar {%
lang2024aifs}%
\begin{APACrefauthors}%
Lang, S.%
, Alexe, M.%
, Chantry, M.%
, Dramsch, J.%
, Pinault, F.%
, Raoult, B.%
\BDBL {}Rabier, F.%
\end{APACrefauthors}%
\unskip\
\newblock
\APACrefYearMonthDay{2024}{}{}.
\newblock
\APACrefbtitle {{AIFS}---{ECMWF}'s data-driven forecasting system.}
  {{AIFS}---{ECMWF}'s data-driven forecasting system.}
\newblock
\APAChowpublished {arXiv preprint arXiv:2406.01465}.
\newblock
\begin{APACrefDOI} \doi{10.48550/arXiv.2406.01465} \end{APACrefDOI}
\PrintBackRefs{\CurrentBib}

\bibitem [\protect \citeauthoryear {%
Liu%
\ \protect \BOthers {.}}{%
Liu%
\ \protect \BOthers {.}}{%
{\protect \APACyear {2021}}%
}]{%
liu2021swin}
\APACinsertmetastar {%
liu2021swin}%
\begin{APACrefauthors}%
Liu, Z.%
, Lin, Y.%
, Cao, Y.%
, Hu, H.%
, Wei, Y.%
, Zhang, Z.%
\BDBL {}Guo, B.%
\end{APACrefauthors}%
\unskip\
\newblock
\APACrefYearMonthDay{2021}{}{}.
\newblock
{\BBOQ}\APACrefatitle {{Swin Transformer}: Hierarchical Vision Transformer
  Using Shifted Windows} {{Swin Transformer}: Hierarchical vision transformer
  using shifted windows}.{\BBCQ}
\newblock
\BIn{} \APACrefbtitle {Proceedings of the IEEE/CVF International Conference on
  Computer Vision} {Proceedings of the ieee/cvf international conference on
  computer vision}\ (\BPGS\ 10012--10022).
\newblock
\begin{APACrefURL}
  \url{https://openaccess.thecvf.com/content/ICCV2021/html/Liu_Swin_Transformer_Hierarchical_Vision_Transformer_Using_Shifted_Windows_ICCV_2021_paper.html}
  \end{APACrefURL}
\PrintBackRefs{\CurrentBib}

\bibitem [\protect \citeauthoryear {%
Loshchilov%
\ \BBA {} Hutter%
}{%
Loshchilov%
\ \BBA {} Hutter%
}{%
{\protect \APACyear {2019}}%
}]{%
loshchilov2019adamw}
\APACinsertmetastar {%
loshchilov2019adamw}%
\begin{APACrefauthors}%
Loshchilov, I.%
\BCBT {}\ \BBA {} Hutter, F.%
\end{APACrefauthors}%
\unskip\
\newblock
\APACrefYearMonthDay{2019}{}{}.
\newblock
{\BBOQ}\APACrefatitle {Decoupled Weight Decay Regularization} {Decoupled weight
  decay regularization}.{\BBCQ}
\newblock
\BIn{} \APACrefbtitle {International Conference on Learning Representations.}
  {International conference on learning representations.}
\newblock
\begin{APACrefURL} \url{https://openreview.net/forum?id=Bkg6RiCqY7}
  \end{APACrefURL}
\PrintBackRefs{\CurrentBib}

\bibitem [\protect \citeauthoryear {%
Mardani%
\ \protect \BOthers {.}}{%
Mardani%
\ \protect \BOthers {.}}{%
{\protect \APACyear {2025}}%
}]{%
mardani2025corrdiff}
\APACinsertmetastar {%
mardani2025corrdiff}%
\begin{APACrefauthors}%
Mardani, M.%
, Brenowitz, N.%
, Cohen, Y.%
, Pathak, J.%
, Chen, C\BHBI Y.%
, Liu, C\BHBI C.%
\BDBL {}Pritchard, M.%
\end{APACrefauthors}%
\unskip\
\newblock
\APACrefYearMonthDay{2025}{}{}.
\newblock
{\BBOQ}\APACrefatitle {Residual Corrective Diffusion Modeling for km-Scale
  Atmospheric Downscaling} {Residual corrective diffusion modeling for km-scale
  atmospheric downscaling}.{\BBCQ}
\newblock
\APACjournalVolNumPages{Communications Earth \& Environment}{6}{}{124}.
\newblock
\begin{APACrefDOI} \doi{10.1038/s43247-025-02042-5} \end{APACrefDOI}
\PrintBackRefs{\CurrentBib}

\bibitem [\protect \citeauthoryear {%
Miyamoto%
\ \BBA {} Takemi%
}{%
Miyamoto%
\ \BBA {} Takemi%
}{%
{\protect \APACyear {2013}}%
}]{%
miyamoto2013transition}
\APACinsertmetastar {%
miyamoto2013transition}%
\begin{APACrefauthors}%
Miyamoto, Y.%
\BCBT {}\ \BBA {} Takemi, T.%
\end{APACrefauthors}%
\unskip\
\newblock
\APACrefYearMonthDay{2013}{}{}.
\newblock
{\BBOQ}\APACrefatitle {A Transition Mechanism for the Spontaneous Axisymmetric
  Intensification of Tropical Cyclones} {A transition mechanism for the
  spontaneous axisymmetric intensification of tropical cyclones}.{\BBCQ}
\newblock
\APACjournalVolNumPages{Journal of the Atmospheric Sciences}{70}{}{112--129}.
\newblock
\begin{APACrefDOI} \doi{10.1175/JAS-D-11-0285.1} \end{APACrefDOI}
\PrintBackRefs{\CurrentBib}

\bibitem [\protect \citeauthoryear {%
Moldovan%
\ \protect \BOthers {.}}{%
Moldovan%
\ \protect \BOthers {.}}{%
{\protect \APACyear {2026}}%
}]{%
moldovan2026aifs}
\APACinsertmetastar {%
moldovan2026aifs}%
\begin{APACrefauthors}%
Moldovan, G.%
, Pinnington, E.%
, Prieto~Nemesio, A.%
, Lang, S.%
, Ben~Bouallègue, Z.%
, Dramsch, J.%
\BDBL {}Chantry, M.%
\end{APACrefauthors}%
\unskip\
\newblock
\APACrefYearMonthDay{2026}{}{}.
\newblock
{\BBOQ}\APACrefatitle {{AIFS Single 1.1.0}: An Update to {ECMWF}'s
  Machine-Learned Weather Forecast Model {AIFS}} {{AIFS Single 1.1.0}: An
  update to {ECMWF}'s machine-learned weather forecast model {AIFS}}.{\BBCQ}
\newblock
\APACjournalVolNumPages{Geoscientific Model Development}{19}{}{4703--4724}.
\newblock
\begin{APACrefDOI} \doi{10.5194/gmd-19-4703-2026} \end{APACrefDOI}
\PrintBackRefs{\CurrentBib}

\bibitem [\protect \citeauthoryear {%
Niu%
, Huang%
, Huang%
\BCBL {}\ \protect \BOthers {.}}{%
Niu%
, Huang%
, Huang%
\BCBL {}\ \protect \BOthers {.}}{%
{\protect \APACyear {2026}}%
}]{%
niu2026hits}
\APACinsertmetastar {%
niu2026hits}%
\begin{APACrefauthors}%
Niu, Z.%
, Huang, W.%
, Huang, S.%
, Wang, Z.%
, Mu, M.%
, Yang, M.%
\BDBL {}Qin, B.%
\end{APACrefauthors}%
\unskip\
\newblock
\APACrefYearMonthDay{2026}{}{}.
\newblock
{\BBOQ}\APACrefatitle {A Regional Artificial Intelligence Model for Skillful
  Typhoon Prediction} {A regional artificial intelligence model for skillful
  typhoon prediction}.{\BBCQ}
\newblock
\APACjournalVolNumPages{npj Natural Hazards}{3}{}{61}.
\newblock
\begin{APACrefDOI} \doi{10.1038/s44304-026-00219-2} \end{APACrefDOI}
\PrintBackRefs{\CurrentBib}

\bibitem [\protect \citeauthoryear {%
Niu%
, Huang%
, Yang%
\BCBL {}\ \protect \BOthers {.}}{%
Niu%
, Huang%
, Yang%
\BCBL {}\ \protect \BOthers {.}}{%
{\protect \APACyear {2026}}%
}]{%
niu2026shtm}
\APACinsertmetastar {%
niu2026shtm}%
\begin{APACrefauthors}%
Niu, Z.%
, Huang, W.%
, Yang, Y.%
, Yang, M.%
, Deng, L.%
, Wang, H.%
\BDBL {}Zhang, X.%
\end{APACrefauthors}%
\unskip\
\newblock
\APACrefYearMonthDay{2026}{}{}.
\newblock
{\BBOQ}\APACrefatitle {Evaluating the {Shanghai Typhoon Model} against
  State-of-the-Art Machine-Learning Weather Prediction Models: A Case Study for
  Typhoon {Danas} (2025)} {Evaluating the {Shanghai Typhoon Model} against
  state-of-the-art machine-learning weather prediction models: A case study for
  typhoon {Danas} (2025)}.{\BBCQ}
\newblock
\APACjournalVolNumPages{Advances in Atmospheric Sciences}{43}{4}{744--750}.
\newblock
\begin{APACrefDOI} \doi{10.1007/s00376-025-5464-8} \end{APACrefDOI}
\PrintBackRefs{\CurrentBib}

\bibitem [\protect \citeauthoryear {%
{NOAA Center for Satellite Applications and Research}%
}{%
{NOAA Center for Satellite Applications and Research}%
}{%
{\protect \APACyear {{\protect \bibnodate {}}}}%
}]{%
starsararchive}
\APACinsertmetastar {%
starsararchive}%
\begin{APACrefauthors}%
{NOAA Center for Satellite Applications and Research}.%
\end{APACrefauthors}%
\unskip\
\newblock
\APACrefYearMonthDay{{\protect \bibnodate {}}}{}{}.
\newblock
\APACrefbtitle {{Tropical cyclone synthetic aperture radar winds}.} {{Tropical
  cyclone synthetic aperture radar winds}.}
\newblock
\APAChowpublished {[Data set]}.
\newblock
\begin{APACrefURL}
  \url{https://www.star.nesdis.noaa.gov/socd/mecb/sar/sarwinds_tropical.php}
  \end{APACrefURL}
\PrintBackRefs{\CurrentBib}

\bibitem [\protect \citeauthoryear {%
{NOAA National Centers for Environmental Prediction}%
}{%
{NOAA National Centers for Environmental Prediction}%
}{%
{\protect \APACyear {{\protect \bibnodate {}}}}%
{\protect \APACexlab {{\protect \BCntND {1}}}}}]{%
gfsarchive}
\APACinsertmetastar {%
gfsarchive}%
\begin{APACrefauthors}%
{NOAA National Centers for Environmental Prediction}.%
\end{APACrefauthors}%
\unskip\
\newblock
\APACrefYearMonthDay{{\protect \bibnodate {}}{\protect \BCntND {1}}}{}{}.
\newblock
\APACrefbtitle {{NOAA Global Forecast System (GFS)}.} {{NOAA Global Forecast
  System (GFS)}.}
\newblock
\APAChowpublished {[Data set]}.
\newblock
\begin{APACrefURL} \url{https://registry.opendata.aws/noaa-gfs-bdp-pds/}
  \end{APACrefURL}
\PrintBackRefs{\CurrentBib}

\bibitem [\protect \citeauthoryear {%
{NOAA National Centers for Environmental Prediction}%
}{%
{NOAA National Centers for Environmental Prediction}%
}{%
{\protect \APACyear {{\protect \bibnodate {}}}}%
{\protect \APACexlab {{\protect \BCntND {2}}}}}]{%
hafsarchive}
\APACinsertmetastar {%
hafsarchive}%
\begin{APACrefauthors}%
{NOAA National Centers for Environmental Prediction}.%
\end{APACrefauthors}%
\unskip\
\newblock
\APACrefYearMonthDay{{\protect \bibnodate {}}{\protect \BCntND {2}}}{}{}.
\newblock
\APACrefbtitle {{NOAA Hurricane Analysis and Forecast System (HAFS)}.} {{NOAA
  Hurricane Analysis and Forecast System (HAFS)}.}
\newblock
\APAChowpublished {[Data set]}.
\newblock
\begin{APACrefURL} \url{https://registry.opendata.aws/noaa-nws-hafs/}
  \end{APACrefURL}
\PrintBackRefs{\CurrentBib}

\bibitem [\protect \citeauthoryear {%
Pathak%
\ \protect \BOthers {.}}{%
Pathak%
\ \protect \BOthers {.}}{%
{\protect \APACyear {2026}}%
}]{%
pathak2026stormcast}
\APACinsertmetastar {%
pathak2026stormcast}%
\begin{APACrefauthors}%
Pathak, J.%
, Cohen, Y.%
, Garg, P.%
, Harrington, P.%
, Brenowitz, N.%
, Durran, D.%
\BDBL {}Pritchard, M.%
\end{APACrefauthors}%
\unskip\
\newblock
\APACrefYearMonthDay{2026}{}{}.
\newblock
{\BBOQ}\APACrefatitle {Kilometer-Scale Convection-Allowing Model Emulation
  Using Generative Diffusion Modeling} {Kilometer-scale convection-allowing
  model emulation using generative diffusion modeling}.{\BBCQ}
\newblock
\APACjournalVolNumPages{Science Advances}{12}{5}{eadv0423}.
\newblock
\begin{APACrefDOI} \doi{10.1126/sciadv.adv0423} \end{APACrefDOI}
\PrintBackRefs{\CurrentBib}

\bibitem [\protect \citeauthoryear {%
Price%
\ \protect \BOthers {.}}{%
Price%
\ \protect \BOthers {.}}{%
{\protect \APACyear {2025}}%
}]{%
price2025gencast}
\APACinsertmetastar {%
price2025gencast}%
\begin{APACrefauthors}%
Price, I.%
, Sanchez-Gonzalez, A.%
, Alet, F.%
, Andersson, T\BPBI R.%
, El-Kadi, A.%
, Masters, D.%
\BDBL {}Willson, M.%
\end{APACrefauthors}%
\unskip\
\newblock
\APACrefYearMonthDay{2025}{}{}.
\newblock
{\BBOQ}\APACrefatitle {Probabilistic Weather Forecasting with Machine Learning}
  {Probabilistic weather forecasting with machine learning}.{\BBCQ}
\newblock
\APACjournalVolNumPages{Nature}{637}{}{84--90}.
\newblock
\begin{APACrefDOI} \doi{10.1038/s41586-024-08252-9} \end{APACrefDOI}
\PrintBackRefs{\CurrentBib}

\bibitem [\protect \citeauthoryear {%
Qu%
, Xu%
, Dong%
, Xiang%
\BCBL {}\ \BBA {} Nie%
}{%
Qu%
\ \protect \BOthers {.}}{%
{\protect \APACyear {2026}}%
}]{%
qu2026tifnet}
\APACinsertmetastar {%
qu2026tifnet}%
\begin{APACrefauthors}%
Qu, H.%
, Xu, H.%
, Dong, L.%
, Xiang, C.%
\BCBL {}\ \BBA {} Nie, G.%
\end{APACrefauthors}%
\unskip\
\newblock
\APACrefYearMonthDay{2026}{}{}.
\newblock
{\BBOQ}\APACrefatitle {Accurate Tropical Cyclone Intensity Forecasts Using a
  Non-Iterative Spatiotemporal Transformer Model} {Accurate tropical cyclone
  intensity forecasts using a non-iterative spatiotemporal transformer
  model}.{\BBCQ}
\newblock
\APACjournalVolNumPages{npj Climate and Atmospheric Science}{9}{}{9}.
\newblock
\begin{APACrefDOI} \doi{10.1038/s41612-025-01279-3} \end{APACrefDOI}
\PrintBackRefs{\CurrentBib}

\bibitem [\protect \citeauthoryear {%
Ramstrom%
, Zhang%
, Ahern%
\BCBL {}\ \BBA {} Gopalakrishnan%
}{%
Ramstrom%
\ \protect \BOthers {.}}{%
{\protect \APACyear {2024}}%
}]{%
ramstrom2024hafs}
\APACinsertmetastar {%
ramstrom2024hafs}%
\begin{APACrefauthors}%
Ramstrom, W.%
, Zhang, X.%
, Ahern, K.%
\BCBL {}\ \BBA {} Gopalakrishnan, S.%
\end{APACrefauthors}%
\unskip\
\newblock
\APACrefYearMonthDay{2024}{}{}.
\newblock
{\BBOQ}\APACrefatitle {Implementation of Storm-Following Nest for the
  Next-Generation Hurricane Analysis and Forecast System ({HAFS})}
  {Implementation of storm-following nest for the next-generation hurricane
  analysis and forecast system ({HAFS})}.{\BBCQ}
\newblock
\APACjournalVolNumPages{Frontiers in Earth Science}{12}{}{1419233}.
\newblock
\begin{APACrefDOI} \doi{10.3389/feart.2024.1419233} \end{APACrefDOI}
\PrintBackRefs{\CurrentBib}

\bibitem [\protect \citeauthoryear {%
Rogers%
, Reasor%
\BCBL {}\ \BBA {} Lorsolo%
}{%
Rogers%
\ \protect \BOthers {.}}{%
{\protect \APACyear {2013}}%
}]{%
rogers2013innercore}
\APACinsertmetastar {%
rogers2013innercore}%
\begin{APACrefauthors}%
Rogers, R.%
, Reasor, P.%
\BCBL {}\ \BBA {} Lorsolo, S.%
\end{APACrefauthors}%
\unskip\
\newblock
\APACrefYearMonthDay{2013}{}{}.
\newblock
{\BBOQ}\APACrefatitle {Airborne Doppler Observations of the Inner-Core
  Structural Differences between Intensifying and Steady-State Tropical
  Cyclones} {Airborne doppler observations of the inner-core structural
  differences between intensifying and steady-state tropical cyclones}.{\BBCQ}
\newblock
\APACjournalVolNumPages{Monthly Weather Review}{141}{}{2970--2991}.
\newblock
\begin{APACrefDOI} \doi{10.1175/MWR-D-12-00357.1} \end{APACrefDOI}
\PrintBackRefs{\CurrentBib}

\bibitem [\protect \citeauthoryear {%
Ronneberger%
, Fischer%
\BCBL {}\ \BBA {} Brox%
}{%
Ronneberger%
\ \protect \BOthers {.}}{%
{\protect \APACyear {2015}}%
}]{%
ronneberger2015unet}
\APACinsertmetastar {%
ronneberger2015unet}%
\begin{APACrefauthors}%
Ronneberger, O.%
, Fischer, P.%
\BCBL {}\ \BBA {} Brox, T.%
\end{APACrefauthors}%
\unskip\
\newblock
\APACrefYearMonthDay{2015}{}{}.
\newblock
{\BBOQ}\APACrefatitle {{U-Net}: Convolutional Networks for Biomedical Image
  Segmentation} {{U-Net}: Convolutional networks for biomedical image
  segmentation}.{\BBCQ}
\newblock
\BIn{} \APACrefbtitle {Medical Image Computing and Computer-Assisted
  Intervention -- MICCAI 2015} {Medical image computing and computer-assisted
  intervention -- miccai 2015}\ (\BPGS\ 234--241).
\newblock
\begin{APACrefDOI} \doi{10.1007/978-3-319-24574-4_28} \end{APACrefDOI}
\PrintBackRefs{\CurrentBib}

\bibitem [\protect \citeauthoryear {%
Stern%
\ \BBA {} Nolan%
}{%
Stern%
\ \BBA {} Nolan%
}{%
{\protect \APACyear {2012}}%
}]{%
stern2012warmcore}
\APACinsertmetastar {%
stern2012warmcore}%
\begin{APACrefauthors}%
Stern, D\BPBI P.%
\BCBT {}\ \BBA {} Nolan, D\BPBI S.%
\end{APACrefauthors}%
\unskip\
\newblock
\APACrefYearMonthDay{2012}{}{}.
\newblock
{\BBOQ}\APACrefatitle {On the Height of the Warm Core in Tropical Cyclones} {On
  the height of the warm core in tropical cyclones}.{\BBCQ}
\newblock
\APACjournalVolNumPages{Journal of the Atmospheric Sciences}{69}{}{1657--1680}.
\newblock
\begin{APACrefDOI} \doi{10.1175/JAS-D-11-010.1} \end{APACrefDOI}
\PrintBackRefs{\CurrentBib}

\bibitem [\protect \citeauthoryear {%
Wang%
\ \BBA {} Wang%
}{%
Wang%
\ \BBA {} Wang%
}{%
{\protect \APACyear {2014}}%
}]{%
wang2014megi}
\APACinsertmetastar {%
wang2014megi}%
\begin{APACrefauthors}%
Wang, H.%
\BCBT {}\ \BBA {} Wang, Y.%
\end{APACrefauthors}%
\unskip\
\newblock
\APACrefYearMonthDay{2014}{}{}.
\newblock
{\BBOQ}\APACrefatitle {A Numerical Study of Typhoon Megi (2010). Part I: Rapid
  Intensification} {A numerical study of typhoon megi (2010). part i: Rapid
  intensification}.{\BBCQ}
\newblock
\APACjournalVolNumPages{Monthly Weather Review}{142}{}{29--48}.
\newblock
\begin{APACrefDOI} \doi{10.1175/MWR-D-13-00070.1} \end{APACrefDOI}
\PrintBackRefs{\CurrentBib}

\bibitem [\protect \citeauthoryear {%
Xu%
, Zhao%
, Dajun%
, Duan%
\BCBL {}\ \BBA {} Xu%
}{%
Xu%
\ \protect \BOthers {.}}{%
{\protect \APACyear {2025}}%
}]{%
xu2025aiwrf}
\APACinsertmetastar {%
xu2025aiwrf}%
\begin{APACrefauthors}%
Xu, H.%
, Zhao, Y.%
, Dajun, Z.%
, Duan, Y.%
\BCBL {}\ \BBA {} Xu, X.%
\end{APACrefauthors}%
\unskip\
\newblock
\APACrefYearMonthDay{2025}{}{}.
\newblock
{\BBOQ}\APACrefatitle {Exploring the Typhoon Intensity Forecasting through
  Integrating {AI} Weather Forecasting with Regional Numerical Weather Model}
  {Exploring the typhoon intensity forecasting through integrating {AI} weather
  forecasting with regional numerical weather model}.{\BBCQ}
\newblock
\APACjournalVolNumPages{npj Climate and Atmospheric Science}{8}{}{38}.
\newblock
\begin{APACrefDOI} \doi{10.1038/s41612-025-00926-z} \end{APACrefDOI}
\PrintBackRefs{\CurrentBib}

\end{thebibliography}

\end{document}